\documentclass[aps,   prl,  twocolumn, superscriptaddress, floatfix, 10pt]{revtex4-2}

\usepackage{graphicx} 
\usepackage{xcolor}
\usepackage[separate-uncertainty = true,multi-part-units=single]{siunitx}
\usepackage{lmodern}
\DeclareSIUnit\gauss{G}
\DeclareSIUnit{\u}{u}

\usepackage{amsfonts,amsmath,amssymb,mathtools}
\usepackage{amsthm}%
\usepackage{mathrsfs}%
\usepackage{textcomp}%
\usepackage{booktabs}%
\usepackage{algorithm}%
\usepackage{algorithmicx}%
\usepackage{algpseudocode}%
\usepackage{listings}%
\usepackage{nicefrac, mathrsfs}
\usepackage{tikz}
\usepackage[hidelinks]{hyperref}
\usepackage[nameinlink]{cleveref}	
\usepackage[percent]{overpic}   
\usepackage{placeins}
\Crefname{equation}{Eq.}{Eqs.}
\Crefname{figure}{Fig.}{Figs.}
\Crefname{table}{Tab.}{Tabs.}
\Crefname{appendix}{Appendix}{Appendices}

\begin{document}

\title{Single-atom transport near unitarity through an ultracold gas beyond mean drag}
\author{Silvia Hiebel}
\affiliation{RPTU University Kaiserslautern-Landau, Department of Physics and State Research
	Center OPTIMAS, Kaiserslautern, Germany}

\author{Julian Feß}
\affiliation{RPTU University Kaiserslautern-Landau, Department of Physics and State Research
	Center OPTIMAS, Kaiserslautern, Germany}

\author{Sabrina Burgardt}
\affiliation{RPTU University Kaiserslautern-Landau, Department of Physics and State Research
	Center OPTIMAS, Kaiserslautern, Germany}

\author{Artur Widera}
\email{email: widera@rptu.de}
\affiliation{RPTU University Kaiserslautern-Landau, Department of Physics and State Research
	Center OPTIMAS, Kaiserslautern, Germany}
    
\date{\today}

\begin{abstract}
    Dissipation and fluctuations govern the motion of particles interacting with their environment.
    In dilute gases, both originate from individual scattering events, yet their interplay in determining the stability of strongly driven particles remains poorly understood.
	Here, we investigate the transport of individual Cesium atoms through an ultracold atomic Rubidium bath using an accelerated optical lattice, where the effective potential barrier provides a controllable energy threshold for collision-induced transport suppression. 
    By comparing transport with and without the bath, we isolate the influence of individual collisions on transport efficiency.
    Collision-resolved Monte Carlo simulations reveal a nonmonotonic velocity dependence of the drag force, approaching the $s$-wave unitarity limit and entering a regime of negative differential drag at high velocities.
    Remarkably, force fluctuations remain approximately constant in this regime, despite the decreasing mean drag force.
    At high drift velocities, these fluctuations are dominated by the stochastic occurrence of collisions rather than by variations in the momentum transferred per collision.
    While the additional potential tilt induced by the mean drag force is too small to account for the observed transport suppression, the energy transferred in individual collisions can exceed the confining potential barrier. 
    In the high-drift $s$-wave regime, we derive an upper bound on the recoil-energy input per bath column density that depends only on the impurity mass.
    The measured transport suppression is consistent with the nonmonotonic acceleration dependence predicted from energy-dependent quantum scattering, whereas simulations with a constant scattering cross section fail to reproduce this behavior.  
    Our results establish threshold-sensitive single-particle transport as a probe of microscopic dissipation and reveal how quantum scattering and collisional fluctuations jointly govern the stability of driven systems.
\end{abstract}
	
    \maketitle

\section{Introduction}
Coupling a particle to its environment gives rise to dissipation and fluctuations in its motion \cite{Kubo.1966}. While macroscopic drag is commonly described in terms of continuum fluid properties, such as viscosity and density, momentum exchange in dilute atomic gases is mediated through individual scattering events \cite{Dieterle.2021,Hohmann.2017, Etrych.2026, Johnson.2011, Hewitt.2024}. Experiments with ultracold gases have demonstrated how a small number of collisions can give rise to effective friction and diffusive motion \cite{Hohmann.2017,Spethmann.2012}. Such systems provide direct access to the microscopic processes underlying dissipative dynamics.

The influence of these collisions becomes particularly interesting when a particle is driven by a periodic potential. 
In a tilted potential, successful transport depends on the balance between the confining barrier and the particle's motional energy. 
While the averaged momentum transfer determines the drag force, the fluctuations and higher moments of individual collisions can become equally important when the motion is sensitive to rare but large perturbations.
This is particularly relevant for escape from metastable potentials, commonly described using continuous damping and stochastic forces \cite{Hanggi.1990,Reimann.2002}. However, the discrete nature of momentum transfer becomes particularly relevant in the few-collision regime \cite{Baule.2023}, where even a weak mean drag force can coexist with substantial transport suppression, as individual momentum kicks may induce escape from the moving potential wells.

Here, we investigate the driven transport of individual cesium-133 (Cs) atoms through a thermal rubidium-87 (Rb) bath using an accelerated optical lattice. In the co-moving lattice frame, the acceleration tilts the periodic potential, while collisions with the Rb atoms introduce dissipation and stochastic momentum transfer. The dynamics occur in a few-collision regime, with imposed velocities ranging from a few to about twenty times the characteristic thermal velocity. The combination of strong driving and discrete collision events allows us to study transport beyond the conventional diffusive limit, as, for example, described by Langevin equations \cite{Kubo.1966, Uhlenbeck.1930}. \\
The accelerated optical lattice provides a controllable external drive, while the coupling to the bath is determined by Cs-Rb scattering. Under our experimental conditions, elastic collisions dominate inelastic processes, allowing us to study how collisional momentum transfer modifies transport dynamics. Comparing transport with and without the bath present during acceleration allows us to account for prior sympathetic cooling and distinguish the effects of cooling and drag.
We examine the results from two perspectives: experimental data and collision-event-based Monte Carlo (MC) simulations.

\section*{Experimental setup and protocol}
Our experimental platform combines a species-selective optical lattice for controlled impurity transport with a thermal atomic bath of independently adjustable density and temperature.
We prepare thermal clouds of Rb atoms at temperatures of \SIrange{250}{1000}{\nano\kelvin} with peak densities of $n_\mathrm{Rb,0}=$ \SIrange{2e12}{2.2e13}{\per\centi\meter\cubed}, corresponding to atom numbers on the order of $10^4-10^5$. We prepare the Rb atoms in the magnetically insensitive state $F=1, m_\mathrm{F}=0$, where $F$ is the total angular momentum and $m_\mathrm{F}$ its projection onto the quantization axis.\\
Independently, we prepare about 25 individual Cs atoms at temperatures of  \SI{4.0+-0.5}{\micro\kelvin} in the energetically lowest hyperfine state $F=3, m_\mathrm{F}=3$. 
Because of their low density, Cs-Cs interactions are negligible, and the atoms form an ensemble of effectively independent single-atom impurities.\\
Both species are confined in a horizontally propagating optical dipole trap.
For controlled transport of the Cs impurities, we employ a one-dimensional optical lattice formed by two counter-propagating laser beams aligned along the horizontal trap axis, denoted as the $z$-direction. 
The lattice operates at the Rb tune-out wavelength of $\lambda_L=$ \SI{790.0185}{\nano\meter}, where the contributions of the two D-lines to the Rb polarizability cancel \cite{LeBlanc.2007, Leonard.2015, Lamporesi.2010}. 
At this wavelength, Cs atoms experience a repulsive lattice potential, whereas the direct optical potential experienced by the Rb bath is strongly suppressed.
This species selectivity allows us to drive the impurity through the bath while minimizing direct perturbations of the bath itself.
We initially transport the Cs atoms to the center of the Rb cloud and subsequently switch off the lattice for an interaction time of \SI{20}{\milli\second}.
During this period, elastic Cs-Rb collisions reduce the influence of the initial transport on the Cs velocity distribution and sympathetically cool the impurities to an estimated temperature of \SI{1.5+-0.5}{\micro\kelvin}.

\begin{figure}[hbt]
 \includegraphics{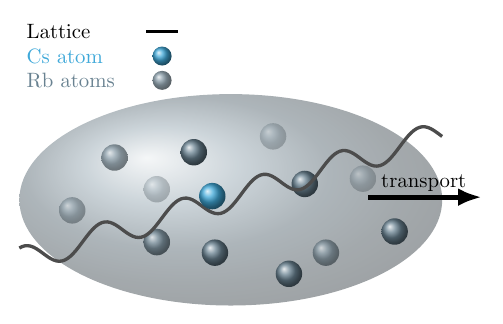}

	\caption[Experimental Scheme]{Scheme of a single-atom drag experiment in a tilted lattice. Single Cs atoms are transported horizontally by an accelerated optical lattice. In the co-moving lattice frame, the acceleration creates an effective tilt of the sinusoidal lattice potential. During extraction from the Rb cloud, collisions with the bath provide dissipation and fluctuations.}\label{fig:exp_setup}
\end{figure}

After sympathetic cooling, we ramp up the lattice potential and extract the Cs atoms from the Rb bath over a travel distance of \SI{300}{\micro\meter}. 
The lattice follows a trapezoidal velocity profile consisting of three equal-duration intervals of constant acceleration, constant velocity, and constant deceleration.
We systematically vary the lattice depth $U_0$ and the acceleration magnitude $a$, thereby controlling both impurity confinement and their velocity relative to the bath.
\Cref{fig:exp_setup} illustrates the experimental configuration; the complete transport sequence is given in \Cref{sec:meas_protocol}.

To distinguish the effects of motional energy, lattice tilt, and collisions during transport, we investigate three experimental configurations. 
First, Cs-only reference measurements without any Rb bath characterize transport in the accelerated lattice.
Second, we remove the Rb bath immediately before transport, following the initial sympathetic cooling stage (no-drag configuration).
Third, we retain the Rb bath during transport (drag configuration). 
Comparing the latter two configurations isolates the influence of collisions during driven transport from the preceding sympathetic cooling, provided that the initial bath conditions are comparable.
Because the bath parameters cannot be reproduced identically in consecutive measurements, we compare drag and no-drag sets with differences of less than 15\% in bath temperature and peak density.

After transport, we image the Cs atom positions in the transport ($z$-) direction. 
Depending on the transport and bath parameters, some Cs atoms remain in the Rb cloud during lattice transport, while others are transported to the target region. We quantify transport using the transport efficiency $\eta_t$, which is the fraction of transported atoms relative to the initial number of Cs atoms. 
Further details of the experimental apparatus are given in Ref.~\cite{Schmidt.2016,Hiebel.2026}.
The optical lattice creates a sinusoidal potential
\begin{equation}
	U(z)=\frac{U_0}{2}\cos\left(\frac{4\pi}{\lambda_L}z\right).
\end{equation}
 The maximum potential depth we can produce is $U_0/k_\mathrm{B}=\SI{210}{\micro\kelvin}$. To tune the lattice potential and transform the standing-wave potential into a traveling wave, we can apply a small frequency detuning to one of the two counterpropagating beams. 
The frequency detuning determines the optical lattice velocity. By varying the detuning in time, we accelerate the lattice, introducing an additional linear potential term in the co-moving frame.
 The resulting moving potential in the co-moving lattice frame is given by
\begin{equation}
	U(z)=\frac{U_0}{2}\cos\left(\frac{4\pi}{\lambda_L}z\right) + ma \cdot z
	\label{eq:tilted_lattice_potential}
\end{equation}
with the mass $m$ of the Cs atoms and the lattice acceleration $a$. \\

The downhill barrier height of this tilted potential is given by 
\begin{equation}
	\tilde U = U_0 \left[ \sqrt{1-f^2}-f\arccos(f) \right]
    \label{eq:downhill_potential}
\end{equation}
with tilt parameter
\begin{equation}
	f	=	\frac{m a \lambda_L}{2\pi U_0},
\end{equation}
where $0\le f < 1$.
For fixed $U_0$, it decreases monotonically with increasing acceleration and vanishes at $f=1$, where the potential no longer supports local minima.
Near a minimum of the untilted lattice, the potential is approximately harmonic, with an axial trapping frequency
\begin{equation}
    \omega_z \simeq 2\sqrt{U_0 E_\mathrm{R}}/\hbar,
\end{equation}
with the recoil energy $E_\mathrm{R}=\hbar^2 k_\mathrm{L}^2/(2m_\mathrm{Cs})$.
In this confining potential, the Lamb-Dicke parameter
\begin{equation}
    \eta_\mathrm{LD}=q\sqrt{\hbar/(2m_\mathrm{Cs}\omega_z)}
\end{equation}
characterizes the coupling between momentum transfer of $\hbar q$ and the motion of the atoms confined in the potential. 
The Lamb-Dicke regime holds for $\eta_\mathrm{LD}\ll 1$, where recoil-induced changes in the motional state are suppressed, so excitations do not kick atoms out of the confining potential. 
For optical recoil, $q$ is determined by the photon wavevector; thus $\eta_\mathrm{LD} \sim 0.18-0.28$. 
For Cs-Rb collisions, however, $q=\frac{\Delta p_z}{\hbar}$ depends on the relative collision velocity and scattering angle $\Theta$. 
The magnitude of the momentum transfer is given by $\Delta p = 2 \mu v_\mathrm{rel} \sin(\Theta/2)\sim \mu v_\mathrm{rel}$, where $\mu=m_\mathrm{Cs}m_\mathrm{Rb}/(m_\mathrm{Cs}+m_\mathrm{Rb})$ is the reduced mass. 
The collisional Lamb-Dicke factor is therefore in the range $0.9-5.2$, indicating that Cs-Rb collisions can excite axial motion and drive atoms out of individual lattice minima. Whether an atom escapes its lattice minimum depends on the transferred energy relative to the effective downhill barrier.

The mean-free path in the Rb bath sets the interaction scale. Because it strongly depends on the bath parameters and the Cs velocity, it can range from \SI{10}{\micro\meter} to \SI{1000}{\micro\meter}.

\subsection{Monte Carlo simulations}
To probe the underlying mechanics, we also simulate atom transport in the tilted lattice in the presence of the Rb bath.
We model the individual interatomic collision events via MC simulations. 
These simulations allow us to trace the overall behavior of the Cs atoms back to individual scattering events during transport. For the simulations, we follow a procedure similar to the measurements: after initialization and sympathetic cooling, we run transport simulations for the drag and no-drag cases.

During the experiment, Cs-Rb collisions govern the momentum exchange between the impurities and the bath.
At sufficiently low collision energies, scattering is dominated by the $s$-wave contribution \cite{Sadeghpour.2000, Julienne.1989, Weiner.1999}.
The scattering cross sections used in the present simulations include only the $s$-wave contribution. At collision energies above approximately $k_\mathrm{B}\times\SI{50}{\micro\kelvin}$ \cite{Anderlini.2005, Jamieson.2003}, corresponding to relative velocities of about \SI{13} {\centi\meter\per\second}, higher partial waves may become relevant. We therefore interpret the results at higher collision velocities within this approximation.

We can model the scattering events via the scattering rate $\Gamma_\mathrm{coll}$ given by \cite{Schmidt.2019b}
\begin{equation}
	\Gamma_\mathrm{coll} = \langle \sigma_\mathrm{tot} \ v_\mathrm{coll} \rangle n_\mathrm{Rb}(\vec{r}_\mathrm{Cs}),
\end{equation}
where $\vec{r}$ is the position of the Cs atom, and $\sigma_\mathrm{tot}=\sigma_\mathrm{el}+\sigma_\mathrm{inel}$ is the scattering cross section, obtained from coupled-channel calculations based on the Cs-Rb molecular interaction potentials and accounting for the internal atomic structure of both species \cite{Schmidt.2019}. 
Here,  $\sigma_\mathrm{el}$ is the  elastic and  $\sigma_\mathrm{inel}$ the inelastic component, and 
$\langle \sigma_\mathrm{tot} \ v_\mathrm{coll} \rangle$ denotes the rate coefficient obtained by averaging $\sigma_\mathrm{tot} \cdot v_\mathrm{coll}$ over the relative-velocity distribution. 
Moreover, $v_\mathrm{coll}$ denotes the relative collision velocity between Cs and Rb atoms, and $n_\mathrm{Rb}(\vec{r})$ is the local Rb bath density at the Cs atom's position.\\
The expected number of collisions along the nominal transport trajectory through the cloud, for a time $t$, is given by
\begin{equation}
	\langle N_\mathrm{coll}\rangle=\bar{\Gamma}_\mathrm{coll} \ t_\mathrm{coll} = \int_0^t n_\mathrm{Rb}(\vec{r}) \langle \sigma_\mathrm{tot} \ v_\mathrm{coll} \rangle \mathrm{d}t.
    \label{eq:N_coll}
\end{equation}
The baths' local density depends on position and peaks at the cloud center.
Since the Cs atom velocities also change with position due to the constant acceleration, we must account for both effects and use the integral in \Cref{eq:N_coll}. Density and relative velocity typically develop in opposite ways along the transport trajectory. \\
\begin{figure*}[hbt]
\centering
		\includegraphics{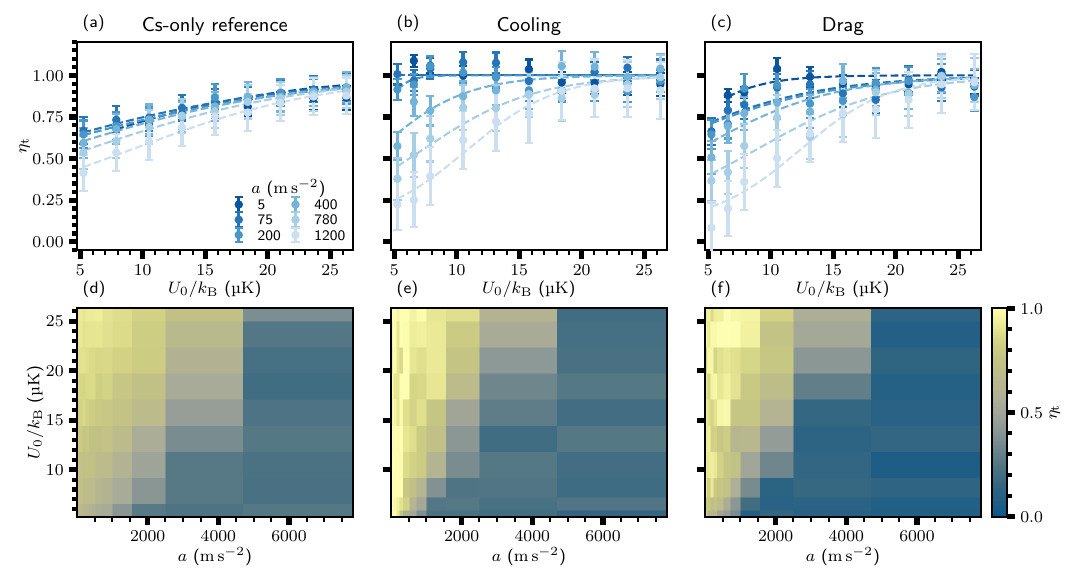}
	\caption[Transport efficiency after sympathetic cooling and during transport]{%
				Transport measurements of individual Cs atoms in an accelerated optical lattice for three different experimental configurations: (a, d) Cs-only reference measurement,
                (b,e) after sympathetic cooling without drag ($T=\SI{379}{\nano\kelvin}, n_\mathrm{Rb,0}=\SI{0.78e13}{\per\centi\meter\cubed}$), (c, f) drag measurements with the Rb bath present during transport ($T=\SI{355}{\nano\kelvin}, n_\mathrm{Rb,0}=\SI{0.90e13}{\per\centi\meter\cubed}$).
				(a -- c) Transport efficiency as a function of lattice depth for different accelerations.
				(d -- f) Corresponding transport efficiencies in the lattice-depth--acceleration parameter space. The no-drag and drag measurements were performed at comparable bath parameters.}
		\label{fig:bath_influence_w_wo}
\end{figure*}
Because the Cs atoms are accelerated, the bath and the Cs atoms are not necessarily in thermal equilibrium.
For a given instantaneous Cs velocity, the relative speed distribution is given by a shifted Maxwell-Boltzmann distribution \cite{Xie.2023}
\begin{equation}
	f(v)=\sqrt{\frac{2}{\pi}}\frac{v}{\sigma_d v_\mathrm{Cs}}\sinh\left( \frac{vv_\mathrm{Cs}}{\sigma_d^2} \right) \exp \left( -\frac{v^2+v_\mathrm{Cs}^2}{2\sigma_d^2} \right)
    \label{eq:shifted_MB}
\end{equation}
with $\sigma_d = \sqrt{\frac{k_\mathrm{B}T_\mathrm{Rb}}{m_\mathrm{Rb}}}$ and $v_\mathrm{Cs} = \vert \vec{v}_\mathrm{Cs} \vert$. The relative velocity in a Cs-Rb collision is given by $\vec{v}_\mathrm{rel} = \vec{v}_\mathrm{Rb} - \vec{v}_\mathrm{Cs}$ and its magnitude by $v=|\vec{v}_\mathrm{rel}|$.
To calculate this velocity at a certain time, we take into account the thermal velocity of the Cs atoms after sympathetic cooling and the lattice velocity, which is determined by the trapezoidal shape, described in the supplementary material (\Cref{sec:meas_protocol}).\\
The interaction takes place at a magnetic field of \SI{460}{\milli\gauss}. As a result, endoergic collisions are suppressed. For Cs atoms with kinetic energies above their thermal energy, the inelastic scattering rate is significantly lower than the elastic scattering rate ($\lesssim 1:30$).

\begin{figure*}
	\centering
	\includegraphics{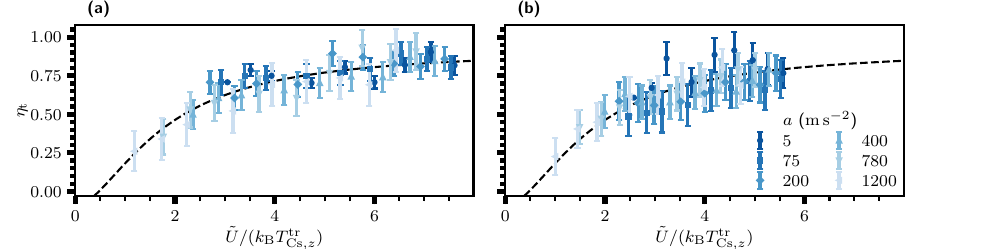}
	
	\caption[Difference in the critical lattice depth]{%
		Influence of bath-induced collisions on transport following sympathetic cooling. Transport efficiency as a function of the downhill lattice barrier normalized by the initial longitudinal Cs thermal energy. a) Without drag, $T_\mathrm{Rb} = \SI{910}{\nano\kelvin}$, $n_\mathrm{Rb,0} = \SI{1.07e13}{\per\centi\meter\cubed}$ b) with drag $T_\mathrm{Rb} = \SI{940}{\nano\kelvin}$, $n_\mathrm{Rb,0} = \SI{1.12e13}{\per\centi\meter\cubed}$. The dashed line represents a logistic fit curve to the data of a). }
	\label{fig:delta_U}
\end{figure*}

\section*{Results}
\subsection{Transport reference and sympathetic cooling}
To characterize transport of individual Cs atoms in the accelerated optical lattice, we first investigate two configurations with no Rb bath during transport: Cs-only reference measurements without prior bath interaction and measurements following sympathetic cooling in the Rb bath.\\
The transport efficiency depends on the lattice depth $U_0$, the acceleration $a$, and the Cs atoms' initial motional energy. 
The lattice depth and acceleration determine the effective downhill barrier, as given by \Cref{eq:downhill_potential}. \\
The Cs-only measurements establish the reference for the following investigation of bath-induced effects. \Cref{sec:reference_transport} characterizes Cs-only transport across the full range of lattice depths and accelerations within the experimental capabilities. 
The transport efficiencies corresponding to the lattice parameters used for the measurements with the Rb bath are shown in \Cref{fig:bath_influence_w_wo} (a) and (d). At fixed acceleration, transport efficiency increases with lattice depth because deeper lattices provide stronger confinement. At higher accelerations, increasing lattice tilt reduces effective confinement, leading to unsuccessful transport over a wider range of lattice depths.

To isolate the sympathetic cooling effect, we analyze the no-drag measurements.
The no-drag results are shown in \Cref{fig:bath_influence_w_wo} (b,e), with bath temperatures $T_\mathrm{Rb}$ and peak densities $n_\mathrm{Rb,0}$ comparable to those of the corresponding drag measurements.
Compared to the Cs-only reference, sympathetic cooling generally increases transport efficiency by reducing the Cs atoms' initial motional energy. 
This effect is especially pronounced at low accelerations and low lattice depths. 
Consequently, smaller lattice depths are sufficient to achieve a given transport efficiency.\\
The lattice acceleration determines the relative influence of the initial Cs temperature versus lattice tilt on transport efficiency. 
At low accelerations, transport is most sensitive to the initial motional energy, whereas at higher accelerations the lattice tilt increasingly dominates the transport behavior. 
The fluctuations in the transport efficiencies are caused by finite atom-number statistics and experimental fluctuations, including fluctuations of the Rb bath during sympathetic cooling.
Hence, comparing drag and no-drag measurements allows us to quantify the influence of collisions during transport.

\subsection*{Collision-induced transport suppression}\label{sec:drag_measurements}
In the main measurements, we observe the transport dynamics of Cs atoms under the influence of the lattice tilt and interactions with the Rb bath. 
The resulting transport efficiencies are shown in \Cref{fig:bath_influence_w_wo} (c,f). 
Compared with the no-drag measurements in panels (b,e), transport efficiency decreases when the bath remains present. 
This suppression is most pronounced for low lattice accelerations and shallow lattice depths. 
Furthermore, the efficiency curves exhibit a more gradual transition from inefficient to efficient transport, indicating that collisions modify the transport dynamics.
The observed reduction in transport efficiency cannot be attributed solely to an additional tilt of the lattice potential caused by the collisional force. 
Even when estimating this force using the $s$-wave unitarity limit, which gives an upper limit for the scattering cross section, the corresponding shift of the characteristic lattice depth remains well below $\SI{1}{\micro\kelvin}$ for typical bath densities (see \Cref{sec:MC_simulations}). 
This shift is below our experimental resolution and too small to account for the observed transport suppression.
However, individual collisions also modify the motional energy of the Cs atoms through stochastic momentum transfer, which can significantly affect the probability of remaining confined in the moving lattice wells. 
Therefore, the observed transport suppression must be understood beyond a description based solely on the mean drag force. 
Despite collision-induced transport suppression, transport efficiencies can still exceed those of the Cs-only reference because of sympathetic cooling beforehand.

To account for the combined influence of lattice tilt and initial Cs temperature, we can write the transport efficiency as a function of the downhill barrier height from \Cref{eq:downhill_potential}, normalized by the longitudinal thermal energy of the Cs atoms $k_B T_{\mathrm{Cs},z}^\mathrm{tr}$, with  $T_{\mathrm{Cs},z}^\mathrm{tr}\sim \SI{1.5}{\micro\kelvin}$.
In the no-drag case, this scaling collapses the transport curves for the investigated accelerations onto one common curve, as shown in \Cref{fig:delta_U} (a), indicating that the ratio of the effective barrier height to the initial motional energy governs transport in the absence of collisions. 
Fitting this curve with a logistic function serves as a reference for the drag measurements in \Cref{fig:delta_U} (b).
Especially for low accelerations, the recorded transport efficiencies lie below the no-drag reference, demonstrating that collisions during transport introduce an additional contribution not captured by the initial energy scaling.

\begin{figure*}[hbt]
	\includegraphics{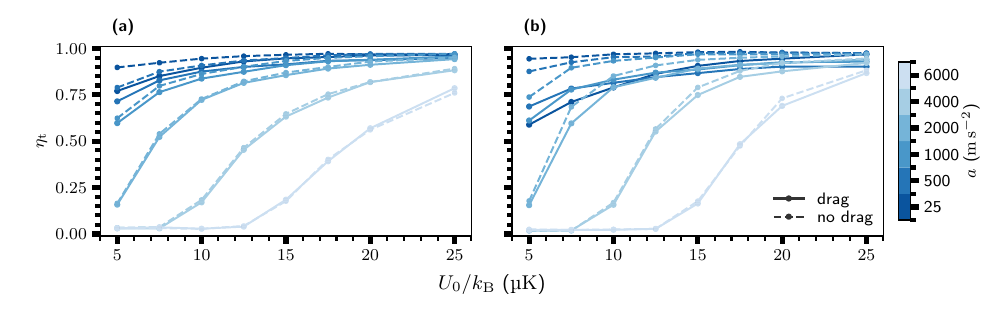}
	\caption[Drag vs. no-drag]{Transport efficiency obtained from the Monte Carlo simulations as a function of lattice depth for different lattice accelerations. Solid lines represent the drag case; dashed lines represent the no-drag case. (a) Results for a Rb bath with $T_\mathrm{Rb}=\SI{500}{\nano\kelvin}$ and $n_\mathrm{Rb,0}=\SI{0.66e13}{\per\centi\meter\cubed}$ (b) Results for a Rb bath with $T_\mathrm{Rb}=\SI{500}{\nano\kelvin}$ and $n_\mathrm{Rb,0}=\SI{2.26e13}{\per\centi\meter\cubed}$}\label{fig:drag_no_drag}
\end{figure*}

To further investigate the interplay between lattice tilt and collisions, we compare the experimental observations with collision-resolved MC simulations.
\Cref{fig:drag_no_drag} shows representative transport efficiencies from the MC simulations for different bath densities at the same temperature. 
At low densities, the transport results with and without drag differ only slightly. 
At high density, the transport suppression is more pronounced, particularly at low accelerations. 
As acceleration increases, lattice tilt starts to dominate transport, and collisions become less influential.

In our accessible parameter regime, we therefore distinguish three regimes. The specific values are influenced by the bath parameters, so only rough guidelines can be provided here. The interaction with the Rb bath is most evident at low accelerations ($\lesssim \SI{1000}{\meter\per\second\squared}$) and shallow lattice depths ($U_0/k_\mathrm{B}\lesssim \SI{15}{\micro\kelvin}$). For medium accelerations ($\SI{1000}{\meter\per\second\squared}\lesssim a_\mathrm{lat}\lesssim \SI{3000}{\meter\per\second\squared}$), drag remains noticeable, but the lattice tilt effect becomes increasingly prominent. At the highest accelerations ($\gtrsim \SI{3000}{\meter\per\second\squared}$), lattice tilt dominates transport. This dependence is most clear in the MC results, which do not suffer from bath fluctuations and provide good statistics. 
Based on these results, we focus the analysis of collision-induced transport suppression on accelerations below \SI{1500}{\meter\per\second\squared}, where the additional bath contribution is most clearly resolved.

\subsection*{Microscopic origin of drag and force fluctuations}

The measurements demonstrate that the Rb bath suppresses lattice transport but do not resolve the individual scattering events responsible for this suppression. 
In particular, the number, timing, and location of the collisions cannot be resolved experimentally. Therefore, we use the MC simulations to investigate the microscopic momentum transfer, the resulting drag force, and fluctuations.

The scattering rates calculated from the Rb density distribution and the velocity profile provide initial insight into the process. 
Within the investigated parameter range, the local collision rate is more sensitive to variations in bath density than to variations in bath temperature (see Appendix \ref{sec:MC_simulations}).

\begin{figure*}
    \centering
        \includegraphics{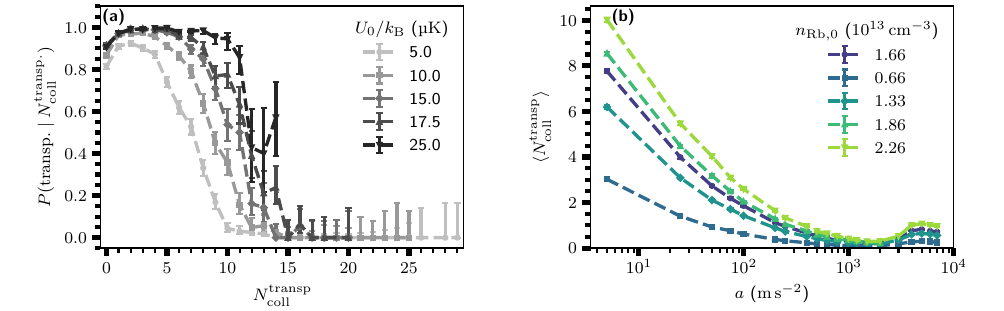}
	\caption[MC simulation results collision numbers]{%
		Collision event results of the MC simulations. (a) Conditional transport probability as a function of the number of collisions during transport for different lattice depths (b) Average number of collisions for the transported atoms as a function of lattice acceleration for different densities at $U_0/k_\mathrm{B} =$ \SI{10}{\micro\kelvin}.
        }
	\label{fig:MC_results_ncoll}
\end{figure*}

The MC simulations provide direct access to the collision statistics. 
First, these simulations allow us to record the number of collisions a single Cs atom undergoes during the transport.
\Cref{fig:MC_results_ncoll} (a) shows the conditional transport probability as a function of the number of collisions for different lattice depths. 
At larger lattice depths, atoms can undergo more collisions while still being transported, since stronger lattice confinement reduces the escape probability. 
The transport outcome thus depends not only on the number of collisions but also on the initial motional state and the stochastic sequence of momentum-transfer events relative to the effective lattice barrier.
Transport failure may therefore result from either individual large momentum kicks or the cumulative effect of several collisions.
The average collision number experienced by successfully transported atoms, shown in \Cref{fig:MC_results_ncoll} (b), generally decreases with increasing lattice acceleration and increases with bath density.
For the lattice depth of $U_0/k_B =$ \SI{10}{\micro\kelvin} considered here, the critical tilt $f=1$ is reached for $a \approx \SI{5.0e3}{\meter\per\second\squared}$.

The slight increase in the mean collision number for high accelerations may be attributed to the breakdown of confinement in the strongly tilted lattice. Here, Cs atoms can leave their moving lattice minima and lag behind the lattice motion, potentially increasing their residence time in the Rb bath.

Beyond the number of collisions, the MC simulations allow us to determine the average momentum transfer on the Cs atoms and its fluctuations as a function of the Cs velocity at the time of collision. These quantities provide microscopic descriptions of dissipative and stochastic forces acting on the transported atoms.

\begin{figure*}
    \centering
        \includegraphics{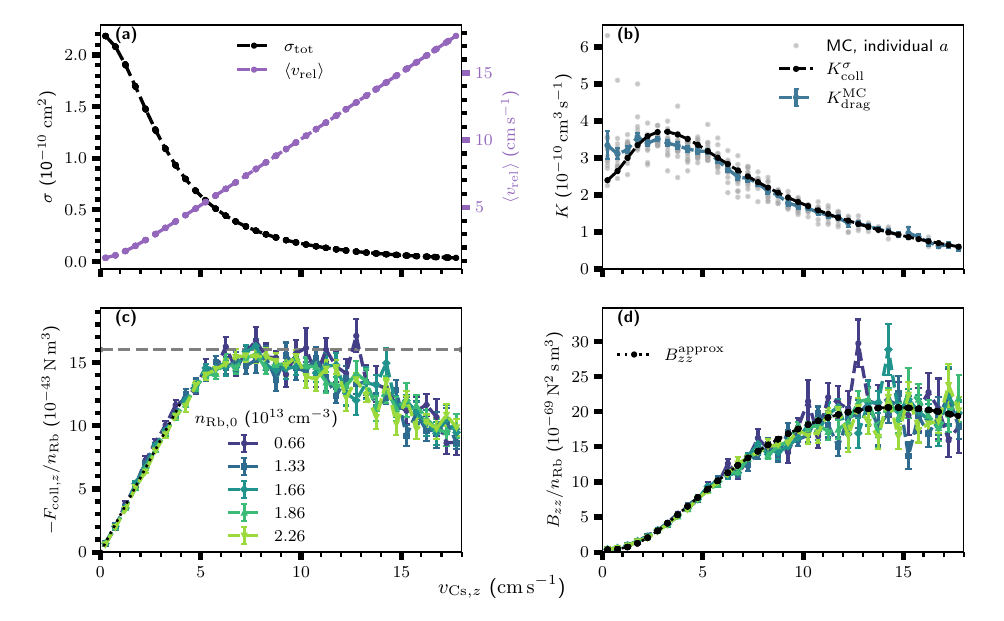}
	\caption[MC simulation results drag force]{%
		Drag force results of the MC simulations as a function of the Cs atom velocity in $z$-direction for a bath with $T_\mathrm{Rb}=\SI{500}{\nano\kelvin}$. (a) Total scattering cross-section and mean relative velocity of the colliding atoms. (b) Effective drag coefficient obtained from MC simulations and comparison with the collision rate coefficient calculated from the scattering cross section. The gray dots represent individual results, the blue curve the MC simulation result from \Cref{eq:K_drag}, and the black line the approximation via the scattering cross section in \Cref{eq:collision_coefficient}. (c) Drag force per bath density for different densities. The dotted line indicates a linear fit to the data for $\SI{0}{\centi\meter\per\second}\le v_{\mathrm{Cs},z} \le \SI{4.0}{\centi\meter\per\second}$. The gray dashed line marks the unitarity limit from \Cref{eq:force_approx_2}. (d) Longitudinal force noise strength per bath density for different densities.}
	\label{fig:MC_results_force}
\end{figure*}

The underlying scattering properties are illustrated in \Cref{fig:MC_results_force} (a). 
While the total scattering cross-section, dominated by its elastic contribution, decreases over the relevant velocity range, the mean relative collision velocity increases with velocity.
The competition between these two effects determines the elastic collision rate coefficient, 
\begin{equation}
	K_\mathrm{coll}(v) \simeq K_\mathrm{el}(v)
	=
	\frac{\Gamma_\mathrm{el}(v)}{n_\mathrm{Rb}(\vec{r})}
	=
	\left\langle
	\sigma_\mathrm{el}(v_\mathrm{rel})v_\mathrm{rel}
	\right\rangle,
	\label{eq:K_coll}
\end{equation}
if the velocity of the Cs atoms initiated by the lattice transport is sufficiently higher than their thermal velocity ($v_d \gg v_\mathrm{therm}$), and neglecting the small contribution of inelastic collisions.

While the collision rate coefficient characterizes the frequency of scattering events, the resulting drag force also depends on the longitudinal momentum transfer $\Delta p_{z,j}$ in each individual collision. Averaging the momentum change over a time interval $\Delta t$ leads to
\begin{equation}
	F_z(v)
	=
	\left \langle \frac{1}{\Delta t}
	\sum_{j\in\Delta t}\Delta p_{z,j} \right \rangle
	\simeq
	\Gamma_\mathrm{coll}(v_{\mathrm{Cs},z})
	\left\langle\Delta p_z\right\rangle_\mathrm{coll}.
	\label{eq:MC_force}
\end{equation}
Here, $v_{\mathrm{Cs},z}$ denotes the longitudinal Cs drift velocity relative to the bath, and the average momentum transfer includes the distribution of relative collision velocities and scattering angles. For positive Cs drift velocities, the mean force is negative, indicating that collisions oppose the directed motion. 

To relate the resulting force to the microscopic scattering properties and characterize the momentum relaxation, we define an effective drag coefficient, obtained from the simulated collisions
\begin{equation}
	K_\mathrm{drag}(v) 	= 	-\frac{F_z(v)} 	{n_\mathrm{Rb}(\vec{r})\mu v}.
	\label{eq:K_drag}
\end{equation}
For isotropic elastic scattering in the drift-dominated ($v_d\gg v_\mathrm{therm}$) regime, the average longitudinal momentum transfer per collision $\langle\Delta p_z\rangle_\mathrm{coll}$ approaches $-\mu v$ and therefore
\begin{equation}
	K_\mathrm{drag}(v)
	\simeq
	K_\mathrm{coll}(v).
	\label{eq:collision_coefficient}
\end{equation}
This approximation is compared to the MC results in \Cref{fig:MC_results_force} (b).
The approximate collapse of the density-normalized MC results further indicates that the mean drag force scales linearly with the Rb density over the investigated parameter range.
Having established the relation between the collision rate coefficient and momentum relaxation, we now examine the velocity dependence of the resulting drag force. The density-normalized force in \Cref{fig:MC_results_force} (c) shows three characteristic velocity regimes. 

At low Cs drift velocities ($\lesssim$ \SI{4.0}{\centi\meter\per\second}), the increase is linear with Cs velocity. Here the atoms experience a force
$\frac{F}{n_\mathrm{Rb}}\simeq -\gamma v_{\mathrm{Cs},z}$,
where $\gamma$ is the effective linear friction coefficient. In this regime, thermal motion contributes significantly to the relative collision velocities. 
Therefore, as expected for slowly moving particles through an isotropic thermal bath \cite{Banks.1966, Kanchanapusakit.2023}, the friction is approximately linear.
Approximating the elastic scattering cross section as constant over the thermal velocity range yields $\gamma(0) \approx \frac{4}{3}\mu K_\mathrm{coll}(0) \approx \SI{2.7e-41}{\kilo\gram\meter\cubed\per\second}$.

At intermediate Cs velocities (\SI{4.0}{\centi\meter\per\second} $\lesssim v_d \lesssim $ \SI{12.0}{\centi\meter\per\second}), the force approaches a broad maximum. To understand this behavior, we consider a drift-dominated limit, meaning the relative velocity can be approximated by the Cs drift velocity.
For isotropic elastic scattering, the mean longitudinal momentum transfer per collision approaches $-\mu v_{\mathrm{Cs},z}$. With $\Gamma_\mathrm{coll}/n_\mathrm{Rb}\simeq\sigma_\mathrm{el}(v)v$, the density-normalized force can be approximated as
\begin{equation}
\frac{F_z(v)}{n_\mathrm{Rb}} \simeq -\mu\sigma_\mathrm{el}(v)v^2 = - \frac{4\pi \hbar^2}{\mu} \sin^2 \delta_0(k),
\label{eq:force_sigma_v2}
\end{equation}
with $k=\mu v/\hbar$ and scattering phase shift $\delta_0$ (see \Cref{sec:MC_simulations}).
Such collision-based descriptions have been used in kinetic theories of particle transport and, more recently, for strongly driven impurities in a degenerate quantum gas \cite{Conde.2008,Kim.2026}.

Within the $s$-wave approximation, the condition $\sin^2 \delta_0(k)\leq 1$ gives an upper bound on the magnitude of the density-normalized force \cite{Gehm.2003,Kim.2026},
\begin{equation}
\left|\frac{F_z}{n_\mathrm{Rb}}\right|_\mathrm{unitarity}
=
\frac{4\pi\hbar^2}{\mu}
\simeq
\SI{1.6e-42}{\newton\meter\cubed}.
\label{eq:force_approx_2}
\end{equation}
The broad maximum observed in MC simulations approaches this unitarity-limited force scale.

In the high-velocity regime, for $v_{\mathrm{Cs},z}\gtrsim \SI{12}{\centi\meter\per\second}$, the collisional force strength decreases again. 
Within the $s$-wave approximation, this behavior is caused by the energy dependence of $\delta_0$: As $\sin^2\delta_0(k)$ decreases, the cross section decreases below its unitarity limit. 
Thus, the force magnitude decreases despite the larger momentum transfer per collision because the scattering cross section decreases faster than $v^{-2}$, resulting in a regime of negative differential friction within the $s$-wave approximation. 
Higher partial waves may modify this behavior at larger collision energies.

The mean collisional force adds to the effective tilt of the lattice potential. 
Treating this force as a small, approximately constant contribution to the lattice tilt, we estimate the corresponding increase $\delta U_c$ in lattice depth required to maintain a fixed downhill barrier height $\tilde{U}$ (see Appendix \ref{sec:MC_simulations}). 
Using the unitarity-limited force from \cref{eq:force_approx_2}, this shift is bounded by
\begin{equation}
    \delta U_c \leq \frac{\lambda_L}{4}\vert F_z \vert_\mathrm{unitarity} = \frac{\pi \hbar^2 n_\mathrm{Rb} \lambda_L}{\mu}.    
\end{equation}
For a typical bath density of $n_\mathrm{Rb}=10^{13}\,\mathrm{cm}^{-3}$, this corresponds to $\delta U_c/k_B \leq 0.23\,\mu$K.
This shift is small compared to the characteristic lattice-depth range over which transport efficiency changes in Figs.~\ref{fig:bath_influence_w_wo} - \ref{fig:drag_no_drag}.
Therefore, the additional lattice tilt produced by the mean drag force alone cannot account for the observed transport suppression. 
In contrast, the characteristic axial energy transfer associated with an individual collision can be comparable to the effective lattice barrier.
In the drift-dominated regime, its mean recoil contribution is given by $\bar{\epsilon}_\mathrm{kick}=\frac{2\mu^2v\mathrm{d}^2}{3m_\mathrm{Cs}}$ (see Appendix \ref{sec:MC_simulations}).
For drift velocities of $5$ and $10\,\mathrm{cm s}^{-1}$, this corresponds to approximately $k_\mathrm{B}\times$\SI{4.2}{\micro\kelvin} and $k_\mathrm{B}\times$\SI{16.7}{\micro\kelvin}, respectively.

Complementary to the mean drag force, we characterize the longitudinal momentum-transfer fluctuations by the force-noise strength 
\begin{equation}
    B_{zz} = \Gamma_\mathrm{coll}\langle (\Delta p_z)^2\rangle_\mathrm{coll},
\end{equation}
which is determined by the collision rate and the second moment of the momentum transfer per collision.
The change in noise as a function of Cs velocity is shown in \Cref{fig:MC_results_force} (d). Initially, the noise is very low and increases approximately quadratically with velocity up to $v_{\mathrm{Cs},z} \approx\SI{5}{\centi\meter\per\second}$. 
At higher velocities, $B_{zz}/n_\mathrm{Rb}$ approaches a plateau at approximately \SI{20e-69}{\newton\squared\second\meter\cubed}, whereas the mean drag force decreases again in this velocity regime.

For statistically independent collision events with locally Poissonian statistics, the longitudinal force noise can be decomposed into two sources: contributions from fluctuations in the number of collisions (count noise) and from variations in the individual momentum kicks (momentum kick noise),
\begin{equation}
	B_{zz}	= 	B_\mathrm{count} + B_\mathrm{kick}	=
	\Gamma_\mathrm{coll}\left[\langle\Delta p_z\rangle^2+\mathrm{Var}(\Delta p_z)\right].
	\label{eq:noise_decomposition}
\end{equation}
This decomposition follows from the compound-Poisson description of stochastic momentum transfer \cite{DiBello.2024,Cavalleri.2010}.

For a white-noise approximation, it corresponds to
\begin{equation}
\langle\delta F_z(t)\delta F_z(t')\rangle = B_{zz}\delta(t-t').
\end{equation}
At small drift velocities, random scattering directions and thermal motion dominate the longitudinal momentum fluctuations. As velocity increases, a systematic momentum-transfer component opposing the Cs motion adds up, and fluctuations in their number and timing become increasingly important.

For $s$-wave scattering, the noise terms approach 
\begin{equation}
	\frac{B_\mathrm{count}}{B_{zz}}\simeq \frac{3}{4}, \qquad \frac{B_\mathrm{kick}}{B_{zz}}\simeq \frac{1}{4},
\end{equation}
which is derived in \Cref{sec:fn_decomp}.
The MC results in \Cref{fig:B_decomp} approach the predicted limiting ratio. Interestingly, a similar mechanism appears in photon recoil diffusion \cite{Gomes.2017}.

The force-noise strength can be approximated across the investigated velocity range by combining the thermal low-velocity contribution obtained with the high-drift contribution from individual collision-induced momentum fluctuations
\begin{equation}
    \frac{B_{zz}}{n_\mathrm{Rb}}\approx 2\gamma k_\mathrm{B}T_\mathrm{Rb}\mu/m_\mathrm{Rb} + \frac{4}{3}\mu^2\sigma_\mathrm{el}(v_{\mathrm{Cs},z})v_{\mathrm{Cs},z}^3,
\end{equation}
which is indicated by the dashed line in \Cref{fig:MC_results_force} (d).
The approximation captures the velocity dependence observed in the Monte Carlo simulations over the full velocity range without introducing additional fitting parameters.


\subsection*{Collision-induced energy transport and transport stability}
The mean collisional force and its fluctuations provide complementary descriptions of momentum relaxation and stochastic energy transfer. We now use these quantities to connect the microscopic collision dynamics to the transport efficiency of Cs atoms confined in moving lattice wells.
This is possible because the collision duration is short compared to the oscillation period in the lattice well so that we can treat each collision as an instantaneous momentum kick.
A longitudinal momentum transfer $\Delta p_z$ changes the axial motional energy by
\begin{equation}
\Delta E_z = u_z\Delta p_z + \frac{(\Delta p_z)^2}{2m_\mathrm{Cs}},
\label{eq:energy_transfer_per_kick}
\end{equation}
where $u_z$ is the instantaneous Cs velocity relative to the moving lattice minimum.
Averaging over collisions gives the collision-induced rate of change of the axial energy,
\begin{equation}
\frac{d\langle E_z\rangle}{dt} = \left\langle u_z F_z(v_\mathrm{d}+u_z) \right\rangle + \frac{\left\langle B_{zz}(v_\mathrm{d}+u_z)\right\rangle} {2m_\mathrm{Cs}}.
\label{eq:energy_change_per_time}
\end{equation}
Here, the first term describes the work performed by the mean collisional force on motion within the lattice well. 
The second term represents the positive recoil-energy contribution originating from stochastic momentum kicks.
In the drift-dominated regime, we approximate the energy input by the second term, neglecting the contribution from motion within the lattice well.
Hence in this limit, the mean drag force and its longitudinal noise are related by
$B_{zz}(v_\mathrm{d}) \simeq \frac{4}{3}\mu v_\mathrm{d}|F_z(v_\mathrm{d})|$.
Neglecting the motion of the Cs atoms within individual lattice wells compared with their drift motion, the recoil-induced axial energy input accumulated during transport is given by
\begin{equation}
    \langle X_\mathrm{kick}\rangle
\simeq
\frac{2\mu}{3m_\mathrm{Cs}}
\int |F_z(z)|\,dz.
\end{equation}
Therefore, the axial recoil-energy contribution is $2\mu/(3m_\mathrm{Cs})\simeq0.26$ of the integrated drag work in this limit. This relation directly connects the microscopic force from the collision-resolved MC simulations to the energy scale governing lattice transport. 

To compare different bath parameters, we must account for bath geometry and the spatial overlap of the two species. For that, we normalize the energy input by the effective Rb column density,
\begin{equation}
\Sigma_\mathrm{Rb}^\mathrm{eff} = \left\langle \int_{z_0}^{\infty}n_\mathrm{eff}(z)\,dz \right\rangle_{z_0}.
\end{equation}
Here, $z_0$ is the initial longitudinal position of the Cs atoms at the start of transport, and $n_\mathrm{eff}$ is the effective Rb density encountered by the Cs atoms along the transport direction.

\begin{figure*}
	\centering
	\includegraphics{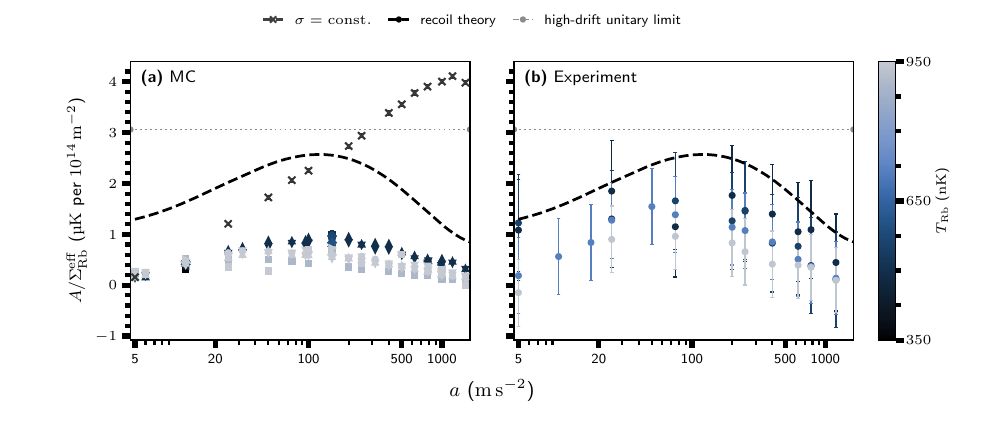}
	\caption[Energy transfer per column density]{
		Collision-induced modification of lattice transport. The signed area $A(a)$ between the drag and no-drag transport-efficiency curves, normalized by the effective Rb column density $\Sigma_\mathrm{Rb}^\mathrm{eff}$, is shown as a function of lattice acceleration for different bath temperatures (color-coded). Positive values indicate transport suppression in the presence of the bath. Energies are expressed in temperature equivalents.
        The black dashed line follows \Cref{eq:energy_input_per_column_density}, indicating the collision-induced recoil-energy prediction. The gray dotted horizontal line represents the $s$-wave unitarity limit from \Cref{eq:s_wave_energy_input_limit}. 
        The comparison is qualitative because the experimental area is evaluated over a finite lattice-depth range and includes effects beyond the recoil approximation.
        (a) MC simulation results for different bath parameters. The gray x-markers denote simulation results with a constant scattering cross-section. (b) Experimental results.}
	\label{fig:e_per_dens}
\end{figure*}
The corresponding density-normalized energy input is given by
\begin{equation}
\frac{\langle X_\mathrm{kick}(a)\rangle} {\Sigma_\mathrm{Rb}^\mathrm{eff}} \simeq \frac{2\mu^2} {3m_\mathrm{Cs}} \left\langle \sigma_\mathrm{el}(v_\mathrm{d})v_\mathrm{d}^2 \right\rangle_{\Sigma},
\label{eq:energy_input_per_column_density}
\end{equation}
where the average is weighted by the local column density along the transport trajectory.
Since we cannot directly measure the Cs velocity at a collision, we relate the drift velocity to the nominal lattice trajectory to evaluate the acceleration dependence in \Cref{eq:energy_input_per_column_density}.
The lattice velocity during acceleration is given by $v_\mathrm{lat}(z,a) = \sqrt{2a(z-z_0)}$, 
for an atom initially at rest in the laboratory frame. We approximate the Cs drift velocity by the local lattice velocity when evaluating \Cref{eq:energy_input_per_column_density}. Thus, the lattice acceleration determines the range of relative collision velocities sampled as the Cs atoms are transported out of the bath.

The expected recoil-induced energy input is bounded by the $s$-wave unitarity limit. In the high-drift approximation, $\sigma_\mathrm{el}(v)\leq 4\pi\hbar^2/(\mu^2v^2)$ gives
\begin{equation}
\frac{\langle X_\mathrm{kick}\rangle} {\Sigma_\mathrm{Rb}^\mathrm{eff}}
\lesssim \frac{8\pi\hbar^2}{3m_\mathrm{Cs}}.
\label{eq:s_wave_energy_input_limit}
\end{equation}
Expressed in units of temperature, this value is approximately $\SI{3.06}{\micro\kelvin}$ per $10^{14}\,\mathrm{m}^{-2}$. 
In the unitarity regime, the reduced scattering cross section compensates for the stronger momentum transfer, so that the change in recoil-energy input per column density is nearly independent of the applied acceleration.
Remarkably, this limiting recoil-induced input per column density depends only on the impurity mass and is independent of the bath-particle mass.

To determine the analogous quantity from experimental transport measurements, we compare the transport efficiencies obtained with and without the Rb bath. Within a simplified threshold model, a Cs atom is considered transported successfully provided its initial axial energy $E_0$ remains below the effective lattice barrier ($E_0<\tilde U$).
Together with energy transfer by collisions, this condition becomes
$E_0+X<\tilde U$, where $X$ denotes the net collision-induced change in axial motional energy.

For an ideal threshold model with identical efficiency normalization $\eta_\mathrm{max}$ in both configurations and barrier-independent distributions of the initial and final motional energies, the signed area between the transport-efficiency curves is proportional to the mean collision-induced change in axial energy. It satisfies
\begin{align}
A(a) &= \int_0^\infty \left[ \eta_\mathrm{no\text{-}drag}(\tilde U,a) - \eta_\mathrm{drag}(\tilde U,a) \right]d\tilde U \nonumber \\
&= \eta_\mathrm{max}\langle X(a)\rangle.
\label{eq:area_between_drag_no_drag}
\end{align}
Experimentally, the integration is restricted to the accessible lattice-depth range, and the transport dynamics may also depend on the sequence of collision events. We therefore use the resulting truncated area as a transport-based proxy for energy transfer rather than a direct measurement of deposited energy.
\Cref{fig:e_per_dens} shows this area, normalized by the effective Rb column density, as a function of lattice acceleration for different bath temperatures. Positive values indicate transport suppression in the presence of the Rb bath.
The dashed line represents the recoil-heating approximation from \Cref{eq:energy_input_per_column_density}, while the dotted horizontal line indicates the s-wave unitarity scale from \Cref{eq:s_wave_energy_input_limit}.

\Cref{eq:energy_input_per_column_density} predicts a nonmonotonic dependence on acceleration: at low accelerations, increasing velocities lead to larger momentum transfer and therefore stronger energy deposition. 
At intermediate accelerations, the velocity dependence of the scattering cross section approaches the unitarity-limited regime, producing a broad maximum. 
At higher accelerations, the decreasing scattering cross section reduces the energy input per column density. 
This nonmonotonic acceleration dependence reflects the same energy-dependent scattering properties that govern the microscopic drag force in \Cref{fig:MC_results_force} (c).
Evaluation of the MC-simulated transport efficiency curves reproduces the nonmonotonic acceleration dependence, as shown in \Cref{fig:e_per_dens} (a).
In contrast, simulations assuming a constant scattering cross section, shown by the gray crosses, do not reproduce the pronounced reduction at high accelerations.
This comparison identifies the energy dependence of the scattering cross section as a key ingredient in the nonmonotonic transport response.
The column-density-normalized transport suppression is more pronounced at lower bath temperatures, where the nonmonotonic acceleration dependence is particularly evident.
The absolute values extracted from the simulated transport curves remain below the recoil-energy prediction, indicating that the transport-based proxy does not quantitatively reproduce the full recoil-energy input.
The experimental results in \Cref{fig:e_per_dens} (b) show a similar acceleration dependence across various bath conditions. However, the data sets do not collapse onto a single curve, and some yield negative values. 
These deviations may reflect experimental drifts and the residual differences in bath parameters between the drag and no-drag measurements.
Additional cooling, variations in initial conditions, and limitations of the simplified threshold model may also contribute. 
Together with the finite lattice-depth range, these effects may account for the quantitative deviations from the recoil-energy prediction.
The qualitative agreement between experiment, collision-resolved simulation, and the energy-dependent scattering model supports the microscopic connection between quantum scattering and transport stability. However, a universal unitarity-limited plateau has not been established experimentally.

\section*{Conclusion}
We investigated the driven transport of individual Cs atoms through a thermal Rb bath in an accelerated optical lattice. Acceleration creates an effectively tilted washboard potential. By comparing Cs-only reference measurements, transport after sympathetic cooling, and transport while the bath is present, we distinguish the effects of initial cooling, lattice tilt, and collisions.

Transport efficiency depends on the competition between the effective lattice barrier and the motional energy of the Cs atoms. Sympathetic cooling increases transport efficiency by reducing the Cs temperature, whereas collisions during transport alter the transport probability through momentum exchange and stochastic fluctuations. The relative importance of these effects depends on the lattice acceleration and the bath parameters.

We identify three approximate transport regimes characterized by the competing influences of collisional drag and lattice tilt opposing Cs transport. As the lattice acceleration increases, collisional drag becomes less influential, while the lattice tilt becomes increasingly prominent.
The measured transport curves indicate a universal transport response for Cs atoms in a tilted optical lattice, with observed deviations attributable to collisional drag.
Collision-resolved Monte Carlo simulations provide insight into the underlying microscopic dynamics during transport. These simulations also identify three distinct regimes of the microscopic drag force: an approximately linear frictional response at low drift velocities, a broad maximum at intermediate velocities approaching the s-wave unitarity-limited force scale, and a reduction at higher velocities due to the energy dependence of the scattering cross section. The corresponding force noise originates from both stochastic fluctuations in the collision number and variations in the momentum transferred by individual collisions.

To connect microscopic scattering with the experimentally observed transport suppression, we relate fluctuations in the longitudinal force to recoil-induced energy transfer. Differences in transport efficiency, normalized by the bath column density, show a nonmonotonic dependence on acceleration, which is in qualitative agreement with the collision-based model. Our results demonstrate that, in the investigated parameter regime, the stability of driven single atoms cannot be described by a mean drag force alone but is governed by the interplay of momentum relaxation and stochastic energy transfer.
Driven single-atom transport thus provides a sensitive probe of microscopic dissipation in dilute atomic environments.

\section*{Acknowledgments}
The authors acknowledge Alexander Guthmann for providing the scattering cross-section data. We thank Giuliano Orso for fruitful discussions.
This work was supported by the Deutsche Forschungsgemeinschaft (DFG, German Research Foundation) via the Collaborative Research Center SFB/TR185 (Project No. 277625399). S.B.\ acknowledges funding by the Studienstiftung des deutschen Volkes. A.W. acknowledges funding by the European Research Council (ERC) under the European Union’s Horizon Europe research and innovation programme (ERC Advanced Grant No. 101200776). 

\section*{Data availability}
The data that support the findings of this study are openly available at the following URL/DOI: \url{https://doi.org/10.5281/zenodo.25183664}

\bibliographystyle{apsrev4-2}
\bibliography{bibliography_paper}{}

@article{Adam.2022,
 author = {Adam, Daniel and Bouton, Quentin and Nettersheim, Jens and Burgardt, Sabrina and Widera, Artur},
 year = {2022},
 title = {Coherent and Dephasing Spectroscopy for Single-Impurity Probing of an Ultracold Bath},
 pages = {120404},
 volume = {129},
 number = {12},
 journal = {Physical Review Letters},
 doi = {10.1103/PhysRevLett.129.120404}
}

@article{Dieterle.2021,
 author = {Dieterle, T. and Berngruber, M. and H{\"o}lzl, C. and L{\"o}w, R. and Jachymski, K. and Pfau, T. and Meinert, F.},
 year = {2021},
 title = {Transport of a Single Cold Ion Immersed in a Bose-Einstein Condensate},
 pages = {033401},
 volume = {126},
 number = {3},
 journal = {Physical review letters},
 doi = {10.1103/PhysRevLett.126.033401}
}

@article{Hohmann.2017,
 author = {Hohmann, Michael and Kindermann, Farina and Lausch, Tobias and Mayer, Daniel and Schmidt, Felix and Lutz, Eric and Widera, Artur},
 year = {2017},
 title = {Individual Tracer Atoms in an Ultracold Dilute Gas},
 pages = {263401},
 volume = {118},
 number = {26},
 journal = {Physical review letters},
 doi = {10.1103/PhysRevLett.118.263401}
}

@article{Julienne.1989,
 author = {Julienne, Paul S. and Mies, Frederick H.},
 year = {1989},
 title = {Collisions of ultracoldtrapped atoms},
 pages = {2257},
 volume = {6},
 number = {11},
 issn = {0740-3224},
 journal = {Journal of the Optical Society of America B},
 doi = {10.1364/JOSAB.6.002257}
}

@article{Kubo.1966,
 author = {Kubo, R.},
 year = {1966},
 title = {The fluctuation-dissipation theorem},
 pages = {255--284},
 volume = {29},
 number = {1},
 issn = {0034-4885},
 journal = {Reports on Progress in Physics},
 doi = {10.1088/0034-4885/29/1/306}
}

@article{Schmidt.2019,
 author = {Schmidt, Felix and Mayer, Daniel and Bouton, Quentin and Adam, Daniel and Lausch, Tobias and Nettersheim, Jens and Tiemann, Eberhard and Widera, Artur},
 year = {2019},
 title = {Tailored Single-Atom Collisions at Ultralow Energies},
 pages = {013401},
 volume = {122},
 number = {1},
 journal = {Physical Review Letters},
 doi = {10.1103/PhysRevLett.122.013401}
}

@article{Spethmann.2012,
 author = {Spethmann, Nicolas and Kindermann, Farina and John, Shincy and Weber, Claudia and Meschede, Dieter and Widera, Artur},
 year = {2012},
 title = {Dynamics of single neutral impurity atoms immersed in an ultracold gas},
 pages = {235301},
 volume = {109},
 number = {23},
 journal = {Physical review letters},
 doi = {10.1103/PhysRevLett.109.235301}
}

@article{Weiner.1999,
 author = {Weiner, John and Bagnato, Vanderlei S. and Zilio, Sergio and Julienne, Paul S.},
 year = {1999},
 title = {Experiments and theory in cold and ultracold collisions},
 pages = {1--85},
 volume = {71},
 number = {1},
 journal = {Reviews of Modern Physics},
 doi = {10.1103/RevModPhys.71.1}
}

@article{Xie.2023,
doi = {10.1088/1361-6587/acc8f9},
url = {https://doi.org/10.1088/1361-6587/acc8f9},
year = {2023},
month = {apr},
publisher = {IOP Publishing},
volume = {65},
number = {5},
pages = {055019},
author = {Xie, Huasheng and Tan, Muzhi and Luo, Di and Li, Zhi and Liu, Bing},
title = {Fusion reactivities with drift bi-Maxwellian ion velocity distributions},
journal = {Plasma Physics and Controlled Fusion}
}

@article{Schmidt.2016,
 author = {Schmidt, Felix and Mayer, Daniel and Hohmann, Michael and Lausch, Tobias and Kindermann, Farina and Widera, Artur},
 year = {2016},
 title = {Precision measurement of the Rb87 tune-out wavelength in the hyperfine ground state F=1 at 790 nm},
 volume = {93},
 number = {2},
 issn = {2469-9926},
 journal = {Physical Review A},
 doi = {10.1103/PhysRevA.93.022507}
}

@article{Sadeghpour.2000,
 author = {Sadeghpour, H. R. and Bohn, J. L. and Cavagnero, M. J. and Esry, B. D. and Fabrikant, I. I. and Macek, J. H. and Rau, A. R. P.},
 year = {2000},
 title = {Collisions near threshold in atomic and molecular physics},
 pages = {R93-R140},
 volume = {33},
 number = {5},
 issn = {0953-4075},
 journal = {Journal of Physics B: Atomic, Molecular and Optical Physics},
 doi = {10.1088/0953-4075/33/5/201}
}

@article{Schmidt.2019b,
 author = {Schmidt, Felix and Mayer, Daniel and Lausch, Tobias and Adam, Daniel and Bouton, Quentin and Hohmann, Michael and Kindermann, Farina and Koch, Jennifer and Nettersheim, Jens and Widera, Artur},
 year = {2019},
 title = {Motional and Spin Dynamics of Individual Neutral Impurities in an Ultracold Gas},
 volume = {256},
 number = {9},
 issn = {0370-1972},
 journal = {physica status solidi (b)},
 doi = {10.1002/pssb.201800710}
}

@article{Anderlini.2005,
 author = {Anderlini, M. and Courtade, E. and Cristiani, M. and Cossart, D. and Ciampini, D. and Sias, C. and Morsch, O. and Arimondo, E.},
 year = {2005},
 title = {Sympathetic cooling and collisional properties of a Rb--Cs mixture},
 volume = {71},
 number = {6},
 issn = {2469-9926},
 journal = {Physical Review A},
 doi = {10.1103/PhysRevA.71.061401}
}

@article{Sawant.2021,
 author = {Sawant, Rahul and Maffei, Anna and Barontini, Giovanni},
 year = {2021},
 title = {Thermalization of a Trapped Single Atom with an Atomic Thermal Bath},
 pages = {2258},
 volume = {11},
 number = {5},
 journal = {Applied Sciences},
 doi = {10.3390/app11052258}
}

@article{Kim.2026,
 author = {Kim, Sooshin and Kim, Yoonsoo and Jang, Seokmin and Park, Jee Woo},
 year = {2026},
 title = {Polaronic Response of a Supersonic Impurity Strongly Coupled to a Bose Condensate},
 journal = {arXiv preprint arXiv:2610.07944},
 url = {https://arxiv.org/pdf/2610.07944},
 doi = {10.48550/arXiv.2610.07944}
}

@article{Conde.2008,
 author = {Conde, L. and Ib{\'a}{\~n}ez, L. F. and Lamb{\'a}s, J.},
 year = {2008},
 title = {Friction-force model for Maxwellian drifting ions in weakly ionized plasmas},
 pages = {026407},
 volume = {78},
 number = {2 Pt 2},
 journal = {Physical review. E, Statistical, nonlinear, and soft matter physics},
 doi = {10.1103/PhysRevE.78.026407}
}

@article{Gehm.2003,
 author = {Gehm, M. E. and Hemmer, S. L. and O'Hara, K. M. and Thomas, J. E.},
 year = {2003},
 title = {Unitarity-limited elastic collision rate in a harmonically trapped Fermi gas},
 volume = {68},
 number = {1},
 issn = {2469-9926},
 journal = {Physical Review A},
 doi = {10.1103/PhysRevA.68.011603}
}

@article{LeBlanc.2007,
 author = {LeBlanc, L. J. and Thywissen, J. H.},
 year = {2007},
 title = {Species-specific optical lattices},
 pages = {053612},
 volume = {75},
 number = {5},
 issn = {2469-9926},
 journal = {Physical Review A},
 doi = {10.1103/PhysRevA.75.053612},
 url = {https://journals.aps.org/pra/abstract/10.1103/PhysRevA.75.053612}
}

@article{Leonard.2015,
 author = {Leonard, R. H. and Fallon, A. J. and Sackett, C. A. and Safronova, M. S.},
 year = {2015},
 title = {High-precision measurements of the Rb87 D -line tune-out wavelength},
 pages = {052501},
 volume = {92},
 number = {5},
 issn = {2469-9926},
 journal = {Physical Review A},
 doi = {10.1103/PhysRevA.92.052501},
 url = {https://journals.aps.org/pra/abstract/10.1103/PhysRevA.92.052501}
}

@article{Lamporesi.2010,
 author = {Lamporesi, G. and Catani, J. and Barontini, G. and Nishida, Y. and Inguscio, M. and Minardi, F.},
 year = {2010},
 title = {Scattering in mixed dimensions with ultracold gases},
 pages = {153202},
 volume = {104},
 number = {15},
 journal = {Physical Review Letters},
 doi = {10.1103/PhysRevLett.104.153202},
 url = {https://journals.aps.org/prl/abstract/10.1103/PhysRevLett.104.153202}
}

@article{Hiebel.2026,
  author  = {Hiebel, Silvia and Burgardt, Sabrina and Fe{\ss}, Julian and Widera, Artur},
  year    = {2026},
  title   = {Single-atom billiards in an ultracold bath with energy-tunable collisions and threshold-sensitive detection},
  journal = {arXiv preprint arXiv:2610.40098} ,
  doi     = {10.48550/arXiv.2610.40098}
}

@article{Cavalleri.2010,
 author = {Cavalleri, A. and Ciani, G. and Dolesi, R. and Hueller, M. and Nicolodi, D. and Tombolato, D. and Vitale, S. and Wass, P. J. and Weber, W. J.},
 year = {2010},
 title = {Gas damping force noise on a macroscopic test body in an infinite gas reservoir},
 url = {https://www.sciencedirect.com/science/article/pii/S0375960110007279},
 pages = {3365--3369},
 volume = {374},
 number = {34},
 issn = {0375-9601},
 journal = {Physics Letters A},
 doi = {10.1016/j.physleta.2010.06.041}
}

@article{DiBello.2024,
 author = {{Di Bello}, Costantino and Majumdar, Rita and Marathe, Rahul and Metzler, Ralf and Rold{\'a}n, {\'E}dgar},
 year = {2024},
 title = {Brownian Particle in a Poisson--Shot--Noise Active Bath: Exact Statistics, Effective Temperature, and Inference},
 url = {https://onlinelibrary.wiley.com/doi/10.1002/andp.202300427},
 pages = {2300427},
 volume = {536},
 number = {4},
 issn = {0003-3804},
 journal = {Annalen der Physik},
 doi = {10.1002/andp.202300427}
}

@article{Gomes.2017,
 author = {Gomes, Naomy D. and Caracanhas, M{\^o}nica A. and Farias, Kilvia M. and Bagnato, Vanderlei S.},
 year = {2017},
 title = {Laser cooling techniques: standard and alternated optical molasses},
 volume = {39},
 number = {4},
 journal = {Revista Brasileira de Ensino de F{\'i}sica},
 doi = {10.1590/1806-9126-rbef-2017-0102}
}

@article{Uhlenbeck.1930,
 author = {Uhlenbeck, G. E. and Ornstein, L. S.},
 year = {1930},
 title = {On the Theory of the Brownian Motion},
 pages = {823--841},
 volume = {36},
 number = {5},
 issn = {0031-899X},
 journal = {Physical Review},
 doi = {10.1103/PhysRev.36.823}
}

@article{Baule.2023,
 author = {Baule, Adrian and Sollich, Peter},
 year = {2023},
 title = {Exponential increase of transition rates in metastable systems driven by non-Gaussian noise},
 url = {https://www.nature.com/articles/s41598-023-30577-0},
 pages = {3853},
 volume = {13},
 number = {1},
 issn = {2045-2322},
 journal = {Scientific Reports},
 doi = {10.1038/s41598-023-30577-0}
}

@article{Hanggi.1990,
 author = {H{\"a}nggi, Peter and Talkner, Peter and Borkovec, Michal},
 year = {1990},
 title = {Reaction-rate theory: fifty years after Kramers},
 pages = {251--341},
 volume = {62},
 number = {2},
 journal = {Reviews of Modern Physics},
 doi = {10.1103/RevModPhys.62.251}
}

@article{Reimann.2002,
 author = {Reimann, P. and {van den Broeck}, C. and Linke, H. and H{\"a}nggi, P. and Rubi, J. M. and P{\'e}rez-Madrid, A.},
 year = {2002},
 title = {Diffusion in tilted periodic potentials: Enhancement, universality, and scaling},
 pages = {031104},
 volume = {65},
 number = {3 Pt 1},
 journal = {Physical review. E, Statistical, nonlinear, and soft matter physics},
 doi = {10.1103/PhysRevE.65.031104}
}

@article{Etrych.2026,
 author = {Etrych, Ji{\v{r}}{\'i} and Morris, Sebastian J. and Fischer, Simon M. and Martirosyan, Gevorg and Ho, Christopher J. and Drescher, Moritz and Salmhofer, Manfred and Hadzibabic, Zoran and Enss, Tilman and Eigen, Christoph},
 year = {2026},
 title = {Fate of an Impurity Strongly Interacting with a Thermal Bose Gas},
 volume = {137},
 number = {19},
 journal = {Physical Review Letters},
 doi = {10.1103/g8gh-vsyq}
}

@article{Johnson.2011,
 author = {Johnson, T. H. and Clark, S. R. and Bruderer, M. and Jaksch, D.},
 year = {2011},
 title = {Impurity transport through a strongly interacting bosonic quantum gas},
 volume = {84},
 number = {2},
 issn = {2469-9926},
 journal = {Physical Review A},
 doi = {10.1103/PhysRevA.84.023617}
}

@article{Hewitt.2024,
 author = {Hewitt, Thomas and Bertheas, Tom and Jain, Manan and Nishida, Yusuke and Barontini, Giovanni},
 year = {2024},
 title = {Controlling the interactions in a cold atom quantum impurity system},
 pages = {035039},
 volume = {9},
 number = {3},
 journal = {Quantum Science and Technology},
 doi = {10.1088/2058-9565/ad4c91},
 url = {https://iopscience.iop.org/article/10.1088/2058-9565/ad4c91}
}

@article{Banks.1966,
 author = {Banks, Peter},
 year = {1966},
 title = {Collision frequencies and energy transfer ions},
 pages = {1105--1122},
 volume = {14},
 number = {11},
 issn = {00320633},
 journal = {Planetary and Space Science},
 doi = {10.1016/0032-0633(66)90025-0}
}

@article{Jamieson.2003,
 author = {Jamieson, M. J. and Sarbazi-Azad, H. and Ouerdane, H. and Jeung, G-H and Lee, Y. S. and Lee, W. C.},
 year = {2003},
 title = {Elastic scattering of cold caesium and rubidium atoms},
 url = {https://iopscience.iop.org/article/10.1088/0953-4075/36/6/301},
 pages = {1085--1097},
 volume = {36},
 number = {6},
 issn = {0953-4075},
 journal = {Journal of Physics B: Atomic, Molecular and Optical Physics},
 doi = {10.1088/0953-4075/36/6/301}
}

@article{Kanchanapusakit.2023,
 author = {Kanchanapusakit, Wittaya and Tanalikhit, Pattarapon},
 year = {2023},
 title = {Force on a moving object in an ideal quantum gas},
 pages = {932--935},
 volume = {91},
 number = {11},
 issn = {0002-9505},
 journal = {American Journal of Physics},
 doi = {10.1119/5.0127334}
}

\newpage
\onecolumngrid
\appendix
\setcounter{secnumdepth}{1}
\crefalias{section}{appendix}

\section{Experimental apparatus and preparation}\label{sec:technical_details}

Our one-dimensional optical lattice is generated by two counterpropagating beams derived from a Ti:Sa laser system operating near \SI{790}{\nano\meter} with an output power of up to \SI{5}{\watt}. A double-pass acousto-optic modulator setup allows precise relative frequency shifts, enabling either a stationary or a traveling optical lattice. The lattice beams have a beam waist of approximately $\SI{29.3}{\micro\meter} $.

The atoms are additionally confined in a crossed optical dipole trap (ODT) generated by two laser beams at a wavelength of \SI{1064}{\nano\meter}, with experimentally measured beam waists and trapping frequencies summarized in \Cref{tab:ODT-params}. The trap potential is modeled using Gaussian beam profiles with experimentally measured beam waists.
The trapping geometry and depth can be adjusted via the beam powers $P_z=P_\mathrm{hor}$ and $P_x=P_\mathrm{vert}$, which also determine the trap frequencies experienced by the atoms.
The lattice beams have a beam waist larger than the horizontal dipole trap beam's waist at \SI{21}{\micro\meter}, ensuring atoms either get lost entirely or remain within the lattice's influence.

\begin{table*}[htb]
	\caption[Overview ODT parameters]{Dipole trap parameters: Trap depth $U_\mathrm{0,ODT}$ and trapping frequencies $\omega_i$ with $i\in\{x,y,z\}$ for both species. The power of the laser beams is fixed to $P_{\mathrm{hor}} = 100 \, \mathrm{mW}$ and $P_{\mathrm{vert}} = 1.6 \, \mathrm{W}$.}
\centering
\begin{tabular}{ c c c c c }
	Atomic species & $U_\mathrm{0,ODT}/k_{\text{B}}$ ($\mathrm{\text{\textmu} K}$)& $\omega_x/(2 \mathrm{\pi})$ (Hz) & $\omega_y/(2 \mathrm{\pi})$ (Hz) & $\omega_z/(2 \mathrm{\pi})$ (Hz) \\ \midrule
	$^{133}\text{Cs}$ & $-43$ & $737$ & $699$ & $34$\\ 
	$^{87}\text{Rb}$ & $-26$ & $699$ & $663$ & $33$\\
\end{tabular}
\label{tab:ODT-params}
\end{table*}

The Rb bath is prepared by evaporative cooling and transferred into the $F=1,m_F=0$ state.
The Cs atoms are prepared using degenerate Raman sideband cooling, reaching temperatures of approximately \SI{4+-0.5}{\micro\kelvin}, and optically pumped into the $F=3,m_F=3$ state.

The crossed optical dipole trap is modeled using Gaussian beam profiles with the experimentally determined waists and focus positions summarized in \Cref{tab:trap_geo}.
\begin{table}[tb]
    \centering
    \caption{Gaussian beam parameters of the crossed optical
    dipole trap. The horizontal beam has a slightly
    elliptical profile. Focus positions are given in the
    $(x,y,z)$ coordinate system.}
    \label{tab:ODT_geometry}
    \begin{tabular}{lcc}
        \toprule
        Beam &
        Waist(s) ($\si{\micro\meter}$) &
        Focus position ($\si{\milli\meter}$) \\
        \midrule
        Vertical &
        $165$ &
        $(52.5,0,0)^\mathrm{T}$ \\
        Horizontal &
        $20.63,\;21.82$ &
        $(0,0,0)^\mathrm{T}$ \\
        \bottomrule
    \end{tabular}
    \label{tab:trap_geo}
\end{table}

\section{Measurement protocol and detection}\label{sec:meas_protocol}

After preparation and cooling, the Cs atoms are loaded into the one-dimensional optical lattice, which enables controlled transport and spatially resolved position measurements. The spatial resolution is limited by the imaging system to approximately \SI{1.4}{\micro\meter}.
Once the lattice is established, the additional dipole trap beam is switched off, and the atoms remain trapped by the horizontal dipole trap beam together with the optical lattice.

At a temperature of \SI{4}{\micro\kelvin}, the Cs atoms have thermal velocities of $\approx$ \SI{0.0224}{\meter\per\second}. We then carefully transport the Cs atoms for approximately \SI{205}{\micro\meter} into the center of the Rb cloud. Once the Cs atoms reach their target position, we ramp down the lattice potential to let them interact with the Rb bath and undergo elastic (sympathetic cooling) \cite{Sawant.2021} and inelastic (spin-exchange) collisions. After a short interaction time of \SI{20}{\milli\second}, sufficient to ensure the atoms' velocities are not affected by the previous lattice transport, we ramp up the optical lattice again.

\begin{figure}
	\includegraphics{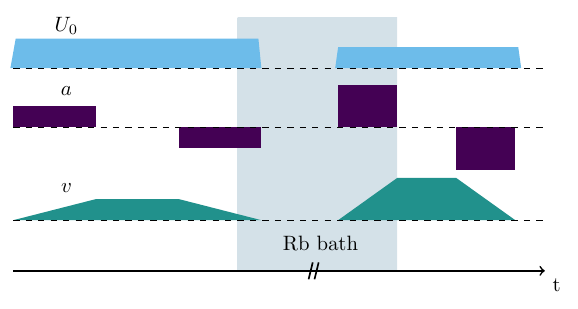}
	\caption[Transport scheme]{Transport scheme for the Cs atoms. The acceleration is plotted in dark purple, the velocity in teal, and the interaction time with the Rb bath is indicated by the light-blue shaded area.}
	\label{fig:transport_scheme}
\end{figure}

Subsequently, the optical lattice is used to extract the Cs atoms from the thermal cloud. We transport the atoms for a distance of \SI{300}{\micro\meter} using a trapezoidal velocity ramp, while systematically varying the lattice depth and acceleration in subsequent measurement runs to investigate transport efficiency and bath-induced drag forces.
The transport into the bath is performed with the same parameters for every measurement: A careful acceleration of \SI{39.5}{\meter\per\second\squared} at a medium lattice depth of $k_\mathrm{B}\times$\SI{18.4}{\micro\kelvin}, while the transport out of the bath is performed with varying lattice acceleration and depth. The Monte Carlo simulations confirm that collisions relevant to transport occur only during the acceleration phase. 
A schematic drawing of the measurement protocol is shown in \Cref{fig:transport_scheme}.

The velocity corresponding to a given detuning of the counterpropagating beam is
$v=\frac{\Delta \omega_L}{2k}$ with detuning $\Delta \omega_L= \omega_{L1}-\omega_{L2}$ between the two laser beams with frequencies $\omega_{L1}$ and $\omega_{L2}$, and wavevector $k=2\pi / \lambda_L$. Each of the three phases in the trapezoidal velocity profile is equally long.

For comparison measurements without drag, the Rb bath is removed immediately after the lattice is ramped up again.
This allows us to distinguish losses caused by the drag force from effects related solely to the initial sympathetic cooling. Due to technical limitations and experimental drifts, identical bath conditions cannot be reproduced perfectly between consecutive measurements.

During transport of the atoms, we reach transport velocities of \SI{0.087}{\meter\per\second} out of the center of the Rb bath for accelerations of \SI{50}{\meter\per\second\squared}, and \SI{0.866}{\meter\per\second} for accelerations of \SI{5000}{\meter\per\second\squared}. The lowest accelerations of \SI{5}{\meter\per\second\squared} lead to velocities of \SI{0.027}{\meter\per\second}, which is about 2.8 times higher than the thermal velocity (\SI{0.01}{\meter\per\second} at \SI{1.5}{\micro\kelvin}) of the atoms. Consequently, the collision dynamics during transport are strongly influenced by the directed lattice motion rather than by purely thermal relative velocities.

The Rb bath can be imaged via time-of-flight imaging (TOF). For this, the atoms are released from the trap, and after a certain time of free expansion, the cloud is imaged via absorption imaging. This allows us to determine the number of atoms, their temperature, and initial density.
We vary the Rb bath temperature over \SIrange{250}{1000}{\nano\kelvin} and the peak density over \SIrange{0.2e13}{2.2e13}{\per\centi\meter\cubed} to balance imaging resolution, stability, and three-body losses.
Assuming a symmetrical distribution of the Cs starting positions around the center of the Rb cloud, the effective Rb column density is given by
\begin{equation}
\Sigma_\mathrm{Rb}^\mathrm{eff} = n_{\mathrm{Rb},0}\sigma_{\mathrm{Rb},z} \sqrt{\frac{\pi}{2}} \prod_{i=x,y} \frac{\sigma_{\mathrm{Rb},i}} {\sqrt{\sigma_{\mathrm{Rb},i}^2+ \sigma_{\mathrm{Cs},i}^2}}.
\label{eq:Rb_column_density}
\end{equation}
$\sigma_{\mathrm{Rb},i}$ and $\sigma_{\mathrm{Cs},i}$ denote the spatial standard deviations of the respective atomic distributions in direction $i$. The radial factors account for the reduced overlap of the Cs atoms with the Rb density distribution. To evaluate the measurement data, we use the measured distribution widths. 

The Cs atoms are imaged by fluorescence imaging while they are still held in the lattice and the horizontal dipole trap beam. 
Right before imaging the Cs atom positions, we push the Rb atoms out of the dipole trap to avoid further losses and falsification of the results after the transport has been performed.

For technical reasons, we cannot perform Rb and Cs imaging in the same experimental run. Because individual measurements fluctuate in both the Rb bath and the Cs atoms, we perform several repetitions (12-15) with the same experimental parameters to obtain sufficient statistics.
These repetitions result in a total measurement time of \SI{13+-2}{\hour} per data set.
We normalize the results to the initial Cs atom number before transport.

\section{Reference transport characterization}\label{sec:reference_transport}

We calibrate our transport and generate reference values for the later combined measurement with the tilted lattice and the drag force induced by the Rb bath. 
We use the full parameter range of our lattice potential: lattice depths up to $U_0/k_\mathrm{B}=$\SI{210}{\micro\kelvin} and accelerations up to $\sim$\SI{43500}{\meter\per\second\squared}.

The transport time $t_\mathrm{transp}$ can be calculated via
\begin{equation}
	t_\mathrm{transp} = \sqrt{\frac{9d}{2a}}
\end{equation}
with transport distance $d$.

\begin{figure}[tb]
    \centering

    \begin{minipage}[t]{0.48\columnwidth}
    \flushleft
    \textbf{(a)}
        \includegraphics[width=\linewidth]{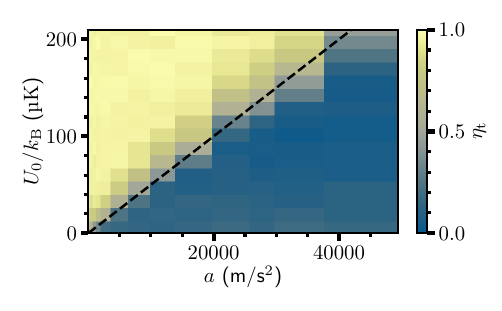}
    \end{minipage}
    \hfill
    \begin{minipage}[t]{0.48\columnwidth}
    \flushleft
        \textbf{(b)}
        \includegraphics[width=\linewidth]{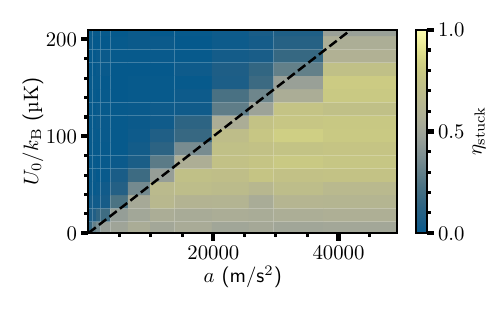}
    \end{minipage}
	
	\caption[Cs transport measurement efficiencies]{Fraction of transported and not transported atoms relative to the lattice depth. (a) Transport efficiency vs. lattice depth and acceleration. The black dashed line represents a fit with \( f(a) = s \cdot a \). (b) Atoms left in the preparation region after transport. The dashed line represents the same fit as in (a).} \label{fig:fast_cs_transport}
\end{figure}

The number of atoms lost between the starting and target regions is negligible, although some atoms may initially be found there without transport due to our trap geometry. For the highest possible lattice accelerations, large lattice depths are required to transport atoms reliably. The curves for the relative number of transported atoms have the same shape for all accelerations, as shown in \Cref{fig:fast_cs_transport}. The characteristic shape of the region with sufficiently high transport fidelity is shown in d): it is a triangle in the lattice depth vs. acceleration plane, within which atoms are transported. In the lower-right part of the graph, the atoms are not transported and remain in their preparation region.
We define a relevant parameter regime for transport parameters in which the transport efficiency of the Cs atoms in the lattice is high. To enable reliable conditions in terms of the Rb baths, we restrict the lattice depth to below $k_\mathrm{B}\times$\SI{30}{\micro\kelvin}, since the transport lattice, although used at the tune-out wavelength of Rb, still influences the cloud, as explained in more detail in \cite{Schmidt.2016,Hiebel.2026}.

To characterize the transition from inefficient to efficient transport, we fit the transport efficiencies with a logistic function
\begin{equation}
	\eta_t(U_0) = \eta_\mathrm{min} + \frac{\eta_\mathrm{max}-\eta_\mathrm{min}}{1+\exp[-(U_0-U_c)/w]}
    \label{eq:logistic_function}
\end{equation}
where $\eta_\mathrm{min}$ and $\eta_\mathrm{max}$ denote the lower and upper asymptotic transport efficiencies, respectively. 
$U_c$ denotes the midpoint of the transition and $w$ its characteristic width.
The critical lattice depth, where the fit curves turn, is $U_\mathrm{c}/k_\mathrm{B}\simeq s*a$, which characterizes the lattice depth at which half of the maximum transport efficiency is reached. 
This relation separates the parameter space in \Cref{fig:fast_cs_transport} into regions of high and low transport efficiency.

The untransported atoms behave as expected; at shallow lattice depths, the transported fraction is reduced. Not all atoms are found in these two regions, indicating losses. This holds especially for shallow lattices below $k_\mathrm{B}\times$\SI{10}{\micro\kelvin}, indicating that the lattice is not deep enough to provide confinement even without transport. This can be explained by the fact that, in addition to the relatively low lattice energies, the potential at, for example, \SI{20000}{\meter\per\second\squared} and $U_0/k_\mathrm{B}=\SI{50}{\micro\kelvin}$ is so strongly tilted that the tilted potential perceived by the atoms is only about $\tilde{U}/k_\mathrm{B}\approx \SI{4.13}{\micro\kelvin}$ deep, and thus the thermal energy of the atoms can be sufficient to escape the potential minima.\\

\subsection*{Atom transport after sympathetic cooling}\label{sec:cooling_measurements}
Inserting the hotter Cs atoms into a cold Rb bath enables sympathetic cooling of the Cs atoms, thereby increasing the transport fraction. 
In a simple picture, Cs atoms can be transported if their temperature is at least lower than the downhill barrier height $\tilde{U}/k_\mathrm{B}$, since temperature determines the atoms' kinetic energy.\\
For the no-drag measurements, we carefully transport the Cs atoms from their preparation region into the Rb bath, avoiding atom loss during transport, and directly after the interaction time push the Rb bath out of the trap before the transport, where the actual measurement begins. Due to technical variations and long-term performance drifts, we estimate the Cs temperature after sympathetic cooling to be in the range of \SI{1.5+-0.5}{\micro\kelvin}, consistent with the results obtained from the Monte Carlo simulations.

\section{Cs-Rb collision model and Monte Carlo simulations}\label{sec:MC_simulations}
\subsection*{Scattering model and collision rates}
Within the $s$-wave approximation, the elastic scattering cross section is determined by the scattering phase shift $\delta_0(k)$,
\begin{equation}
    \sigma_\mathrm{el}(v)
    = \frac{4\pi\hbar^2}{(\mu v)^2}
    \sin^2\delta_0\left(\frac{\mu v}{\hbar}\right),
    \label{eq:sigma_el_v}
\end{equation}
where $v$ is the relative collision velocity and $\mu=m_\mathrm{Cs}m_\mathrm{Rb}/(m_\mathrm{Cs}+m_\mathrm{Rb})$ is the reduced mass.

The local collision rate is given by \cite{Adam.2022}
\begin{equation}
    \Gamma_\mathrm{coll}
    = n_\mathrm{Rb}(\vec{r}_\mathrm{Cs})
    \langle \sigma_\mathrm{tot} v_\mathrm{coll}\rangle,
\end{equation}
where $n_\mathrm{Rb}(\vec{r}_\mathrm{Cs})$ is the Rb density at the Cs position and $\langle \sigma_\mathrm{tot}v_\mathrm{coll}\rangle$ denotes the rate coefficient averaged over the relative-velocity distribution.

\begin{figure}[hbt]
	\includegraphics{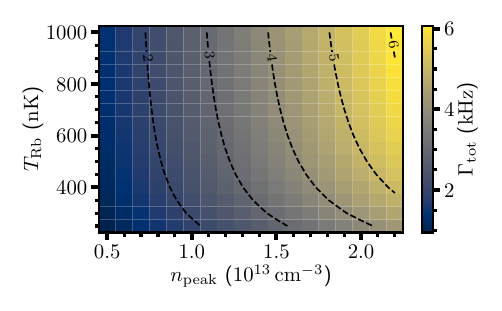}\\
	\caption[Scattering rate as a function of bath peak density and bath temperature]{Scattering rate as a function of bath peak density and bath temperature at a velocity of \SI{5}{\centi\meter\per\second}. The dashed lines indicate distinct scattering rates of \SIrange{2}{6}{\kilo\hertz}. }\label{fig:scat_rate}
\end{figure}

The expected number of collisions, assuming transport through the whole cloud, which takes a time $t$ is given by
\begin{equation}
	\langle N_\mathrm{coll}\rangle=\bar{\Gamma}_\mathrm{coll} \ t = \int_0^t n_\mathrm{Rb}(\vec{r}_\mathrm{Cs}) \langle \sigma_\mathrm{tot} \ v_\mathrm{coll} \rangle \mathrm{d}t .
\end{equation}
The bath density depends on position and is highest at the center of the cloud.
In particular, the Cs velocity increases while the bath density generally decreases as the atom moves away from the cloud center.
\Cref{fig:scat_rate} shows an exemplary distribution of the scattering rate as a function of bath peak density and temperature for a velocity of \SI{5}{\centi\meter\per\second}, which is achieved after \SI{25}{\micro\meter} transport with an acceleration of \SI{50}{\meter\per\second\squared}. 

Because the Cs atom accelerates, the bath and Cs atoms are not necessarily in thermal equilibrium, so the velocity distribution follows the shifted Maxwell-Boltzmann distribution in \Cref{eq:shifted_MB}.
To calculate this velocity at a given time, we account for the thermal velocity of the Cs atoms after sympathetic cooling (which is sampled independently in the MC simulation) and the lattice velocity, which is determined by the trapezoidal shape described in \Cref{sec:meas_protocol}.

\subsection{Collisional energy transfer}

The energy transferred by a single collision provides a characteristic scale for the transport dynamics. In the drift-dominated regime, it is given by $\bar{\epsilon}_\mathrm{kick}=\frac{2\mu^2v_\mathrm{d}^2}{3m_\mathrm{Cs}}$. Comparing this energy with the effective downhill lattice barrier yields the characteristic velocity
\begin{equation} 
v_\times \simeq \sqrt{ \frac{3m_\mathrm{Cs}\tilde U} {2\mu^2} }.
\label{eq:kick_out_vel}
\end{equation}
Below this scale, multiple collisions may be required to trigger an escape, whereas above it, even a single, sufficiently large momentum transfer can overcome the lattice barrier. This transition provides a microscopic interpretation of the crossover from cumulative energy input from collisions to escape via single collisions during driven lattice transport.
For typical experimental parameters, it corresponds to accelerations in the order of \SIrange{100}{200}{\meter\per\second\squared}.

\subsection*{Monte Carlo implementation}

We simulate individual interatomic collision events using Monte Carlo methods.
The Rb bath is modeled as a thermal classical gas distributed according to the three-dimensional dipole trap potential, including gravity.
The Cs atoms experience the same external potentials and are additionally confined by the optical lattice, which follows the experimental transport protocol.

We calculate the trajectories of 5000 Cs atoms per parameter set by integrating Newton's equations of motion using the velocity Verlet algorithm.
The simulation time step is chosen according to the lattice oscillation frequency,
\begin{equation}
    \Delta t
    = \frac{0.01}{
    \sqrt{2U_0 k_\mathrm{lat}^2/m_\mathrm{Cs}}},
\end{equation}
where $k_\mathrm{lat}$ is the lattice wave vector.
Typical time steps are \SIrange{20}{50}{\nano\second}.
Additional time steps are introduced at key points of the experimental sequence, including the end of the initial Cs-Rb interaction and the beginning and end of lattice transport.

We assume independent, instantaneous $s$-wave collisions.
At each time step, we create a random Rb collision partner for each Cs atom, with velocity drawn from a Maxwell-Boltzmann distribution. The local collision probability is calculated via the scattering rates as $P_\mathrm{tot} = 1-\exp(-\Gamma_\mathrm{tot}(E_\mathrm{coll},B,\vec{r})\delta t)$ with local collision rate $\Gamma_\mathrm{tot}(E_\mathrm{coll},B,\vec{r})=\Gamma_\mathrm{el}+\Gamma_\mathrm{se}$, and compared to a uniformly distributed random number to decide whether a collision actually occurs. If a collision occurs, we determine its type from the ratio of elastic to inelastic scattering cross-sections. The sum of these probabilities is unity. We also choose the direction of the two particles after a collision randomly.

We simulate both experimental configurations: with the Rb bath present during transport (drag) and with the bath removed immediately before transport (no drag).
Both simulations include the preceding \SI{20}{\milli\second} Cs-Rb interaction period.

During sympathetic cooling, the ratio of elastic to inelastic collisions is approximately in the range of $35:1$ to $40:1$.
During accelerated transport, this ratio can increase to about $200:1$, depending on the bath and lattice parameters.

\subsection*{Collision-induced recoil-energy transfer}

The collision-resolved simulations also provide access to the momentum transferred to the Cs atoms and its fluctuations.
For isotropic elastic scattering in the drift-dominated regime, the longitudinal force noise approaches
\begin{equation}
B_{zz}(v_\mathrm{d}) \simeq \frac{4}{3} n_\mathrm{Rb}\mu^2 \sigma_\mathrm{el}(v_\mathrm{d}) v_\mathrm{d}^3. 
\end{equation}
Consequently, the mean energy deposited by the stochastic kicks during a traversal of the Rb bath can be approximated as
\begin{equation}
\langle X_\mathrm{kick}(a)\rangle \simeq \frac{2\mu^2}{3m_\mathrm{Cs}} \int n_\mathrm{eff}(z) \sigma_\mathrm{el}[v_\mathrm{d}(z,a)] v_\mathrm{d}(z,a)^2,dz,
\label{eq:mean_energy_kicks}
\end{equation}
where $n_\mathrm{eff}(z)$ accounts for the spatial overlap between the Cs atoms and the Rb bath.
This approximation relates the stochastic momentum transfer to the collision-induced energy input during lattice transport.

\subsection*{Mean-force-induced shift of the lattice depth}

The mean collisional drag force opposes the directed motion of the Cs atoms. 
If the mean collisional force is sufficiently small and effectively constant, the corresponding change in lattice depth required to maintain a fixed downhill barrier height is given by
\begin{equation}
    \tilde{U}\simeq \frac{\lambda_\mathrm{L}|F_z|}{2\pi}\frac{\arccos(f)}{\sqrt{1-f^2}}\le\pi \hbar^2n_\mathrm{Rb}\lambda_\mathrm{L}/\mu
    \label{eq:crit_lat_depth_s_wave}
\end{equation}
using the definitions \Cref{eq:downhill_potential} and \Cref{eq:force_sigma_v2}.
The inequality holds within the $s$-wave approximation.
However, this shift is too small to be determined experimentally with our typical bath densities, as it is on the order of $\ll \SI{1}{\micro\kelvin}$. The actual shift is expected
to be smaller because the Cs atoms experience a spatially varying bath density and the collisional force generally remains below the unitarity limit.
Consequently, the additional lattice tilt caused by the mean collisional force cannot be reliably resolved in the present measurements. The experimentally observed transport suppression must therefore also account for collision-induced changes in the Cs atoms' motional energy.

\section{Longitudinal force-noise composition}\label{sec:fn_decomp}
The composition of the force-noise term depends strongly on the Cs velocity. 
At small Cs drift velocities, $B_\mathrm{kick}$ dominates. Here, the mean longitudinal momentum transfer per collision is small, and the thermal motion and random scattering directions generate a spread of momentum kicks. Consequently, $B_\mathrm{kick}/B_{zz}$ approaches unity for Cs velocities up to $\approx$ \SI{1.5}{\centi\meter\per\second}, while the collision-count contribution is small.
As the drift velocity increases, the decomposition shifts to a different regime. Individual collisions acquire a systematic momentum-transfer component opposing the Cs motion, so \(\langle\Delta p_z\rangle^2\) grows and the random occurrence of these directed collisions becomes the dominant source of force noise. 
The momentum change is given by
\begin{equation}
\Delta p_z=\mu v(\cos\theta-1)
\end{equation}
with scattering angle $\Theta$, yielding
\begin{equation}
\langle\Delta p_z\rangle=-\mu v,
\qquad
\operatorname{Var}(\Delta p_z)=\frac13\mu^2v^2.
\end{equation}
Therefore, for Poisson-distributed collision counts, this leads to 
\begin{equation}
    B_\mathrm{count}=\Gamma_\mathrm{coll}\mu^2v^2,
\qquad
B_\mathrm{kick}=\frac13\Gamma_\mathrm{coll}\mu^2v^2.
\end{equation}

The mean drag and its fluctuations emerge from the same underlying binary Cs–Rb scattering process: thermal kick fluctuations dominate close to zero drift, while directed collisional shot noise governs the driven regime.

\begin{figure}
	\centering
	\includegraphics{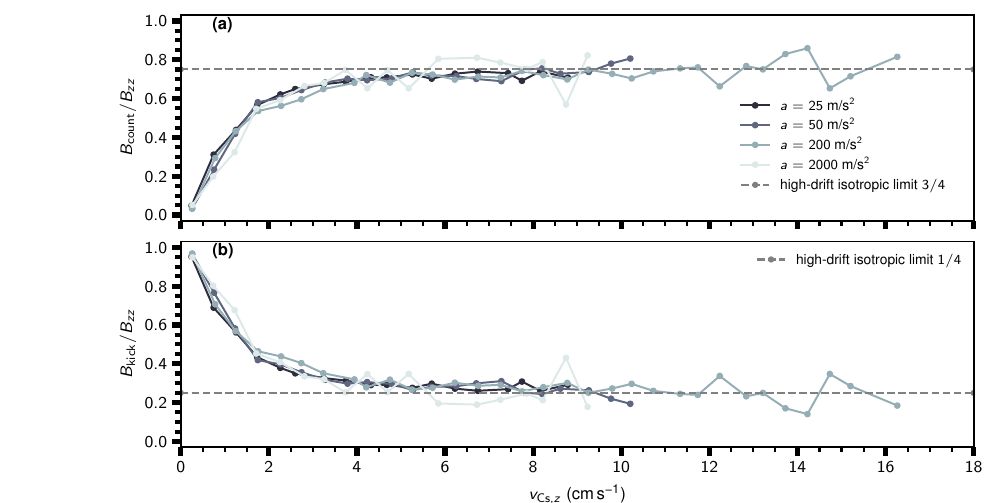}
	\caption[Force noise decomposition]{
		Force noise decomposition. a) Fraction of the count noise of the total force noise. b) Fraction of the kick noise of the total force noise. Both noise parts add up to unity. As velocity increases, the count-noise component strengthens, while the kick noise, which reflects scattering in random directions, decreases.}
	\label{fig:B_decomp}
\end{figure}

For $s$-wave scattering, $\langle \cos^2 \Theta \rangle = \frac{1}{3}$ and $\langle (\Delta p_z)^2\rangle = \frac{4}{3}\mu^2v_{\mathrm{Cs},z}^2$. Therefore, the variance is given as $\mathrm{Var}(\Delta p_z)=\frac{1}{3}\mu^2v_{\mathrm{Cs},z}^2$
Consequently, the noise terms approach 
\begin{equation}
	\frac{B_\mathrm{count}}{B_{zz}}\simeq \frac{3}{4}, \qquad \frac{B_\mathrm{kick}}{B_{zz}}\simeq \frac{1}{4}.
\end{equation}

\end{document}